\documentclass[superscriptaddress,a4paper,tightenlines,nofootinbib,floatfix,11pt]{article}
\usepackage{jheppub}

\usepackage[T1]{fontenc}
\usepackage{microtype}
\usepackage{setspace}
\usepackage{multirow,array}
\usepackage{amsmath,amssymb}
\usepackage{graphicx}
\usepackage{color}
\usepackage{url}
\usepackage{feynmp}
\usepackage{slashed}
\usepackage{multirow}
\usepackage{footmisc}
\usepackage{hyperref}
\usepackage[scientific-notation=true]{siunitx}
\usepackage{dsfont}
\usepackage{cancel}
\usepackage{tikz}
\usepackage{soul}
\usepackage[compat=1.0.0]{tikz-feynman} 
\usepackage{arydshln}
\usepackage{booktabs,dcolumn,multirow}

\tikzfeynmanset{
  every dot={/tikz/fill=red!30,/tikz/inner sep=1.5pt},
}

\hypersetup{
   colorlinks=true,       
   linkcolor=blue,        
   citecolor=red,         
   filecolor=magenta,      
   }
   
\title{Lepton Number Violation in the Type-II Seesaw Model at a Muon Collider}

\author[1]{K.S. Babu,}
\author[2]{Rahool Kumar Barman,}
\author[1]{and Dorival Gon\c{c}alves}
\affiliation[1]{Department of Physics, Oklahoma State University, Stillwater, OK, 74078, USA}
\affiliation[2]{Department of Physics, Indian Institute of Technology Madras, Chennai 600036, India}

\emailAdd{babu@okstate.edu}
\emailAdd{rahoolbarman@iitm.ac.in}
\emailAdd{dorival@okstate.edu}

\abstract{The observation of lepton number violation (LNV) by two units at colliders would provide compelling evidence for the Majorana nature of neutrinos. In the type-II seesaw model for neutrino mass generation, however, the four-lepton and four-$W$ channels that drive the current LHC searches for doubly charged scalars conserve lepton number. We investigate the prospects for probing LNV at a $\sqrt{s}=10~\mathrm{TeV}$ muon collider through the process $\mu^+\mu^-\to\delta^{++}\delta^{--}\to \ell^\pm\ell^{\prime\pm}+\mathrm{jets}$, where one scalar decays into same-sign leptons and the other into same-sign $W$ bosons, both decaying hadronically. This final state carries two units of lepton number and simultaneously probes the Yukawa
and trilinear scalar interactions responsible for Majorana neutrino mass generation. Exploiting the correlation between the invariant mass of the same-sign lepton pair and the recoil mass against it, we find that a muon collider with an integrated luminosity of $10~\mathrm{ab}^{-1}$ can probe doubly charged scalar masses up to $m_{\delta^{\pm\pm}}\simeq 4.8~\mathrm{TeV}$ at $95\%$ confidence level for a triplet vacuum expectation value of $v_\Delta \simeq 3\times10^{-5}~\mathrm{GeV}$. This extends the projected sensitivity from $700~\mathrm{GeV}$ at the high-luminosity LHC to multi-TeV masses near the kinematic limit for doubly charged scalar pair production followed by their lepton number violating decays.}

\begin{document}

\maketitle

\section{Introduction}
\label{sec:intro}

Whether neutrinos are Dirac or Majorana particles is one of the central open questions in particle physics. The answer is tied to lepton number, which is conserved by Dirac mass terms and violated by two units, $|\Delta L|=2$, by Majorana mass terms. Lepton number violation (LNV) by two units is therefore the defining signature of Majorana neutrinos. Majorana masses can be generated at tree level~\cite{Ma:1998dn} through the exchange of heavy fermion singlets, scalar triplets, or fermion triplets, which define the seesaw models of type I~\cite{Minkowski:1977sc,Yanagida:1979as,GellMann:1979ss,Mohapatra:1979ia}, type II~\cite{Magg:1980ut,Lazarides:1980nt,Mohapatra:1980yp,Cheng:1980qt,
Schechter:1981cv}, and type III~\cite{Foot:1988aq}, respectively. They can also be induced radiatively at one~\cite{Zee:1980ai,Ma:2006km}, two~\cite{Zee:1985id,Babu:1988ki}, or three loops~\cite{Krauss:2002px}, as reviewed in Refs.~\cite{Cai:2017mow,Babu:2019mfe}. The type-II seesaw is particularly minimal, as it extends the Standard Model (SM) by a single multiplet, a scalar triplet with hypercharge $Y=1$. As the Yukawa coupling matrix of the triplet to the leptons is proportional to the neutrino mass matrix, the relative rates of the leptonic decays of the new scalars are determined by the neutrino masses, mixing angles, and phases~\cite{Han:2007bk,Akeroyd:2007zv,Garayoa:2007fw,Perez:2008zc,FileviezPerez:2008jbu,Melfo:2011nx}.

The most sensitive low-energy probe of LNV is the neutrinoless double beta decay of nuclei~\cite{PhysRev.56.1184,Rodejohann:2011mu,Agostini:2022zub,KamLAND-Zen:2024eml}, which produces an $e^-e^-$ pair in the final state. For light Majorana neutrino exchange, its rate is controlled by the $ee$ element of the neutrino mass matrix in the flavor basis. High-energy colliders extend the search for LNV to other lepton flavors and both charge assignments, providing access to $|\Delta L|=2$ processes involving $e^\pm e^\pm$, $e^\pm\mu^\pm$, and $\mu^\pm\mu^\pm$ pairs. By the generalized black-box theorem~\cite{Schechter:1981bd,Hirsch:2006yk}, the observation of LNV in any of these channels would imply a nonzero Majorana contribution to the neutrino mass matrix~\cite{Babu:2022ycv,Peng:2015aga,Babu:2025lsk}.

Most LNV studies at hadron colliders are based on $pp\to\ell^\pm\ell^{\prime\pm}+{\rm jets}$, where the two leptons carry the same charge and no neutrinos are produced. These channels, which carry a lepton number of 2 units in the final states, have been explored in the context of left-right symmetric models~\cite{Keung:1983uu,Gninenko:2006br,Maiezza:2010ic,Nemevsek:2011hz,Chen:2011hc,Chakrabortty:2012pp,Aguilar-Saavedra:2012grq,Han:2012vk,Chen:2013foz,Dev:2013wba,Dutta:2014dba,Gluza:2015goa,Ng:2015hba,Maiezza:2015lza,Deppisch:2015qwa,Degrande:2016aje,Dev:2016dja,Roitgrund:2017byx,Nemevsek:2018bbt}, as well as in type-I seesaw~\cite{Dicus:1991fk,Datta:1993nm,Ali:2001gsa,Han:2006ip,Kersten:2007vk,delAguila:2007qnc,Atre:2009rg,Alva:2014gxa,Das:2015toa,Das:2016hof,Das:2017gke,Drewes:2019byd,Fuks:2020att}, type-II seesaw~\cite{Babu:2022ycv,Bolton:2024thn}, and radiative neutrino mass models~\cite{Babu:2022ycv,Babu:2025lsk}. Left-right symmetric models are of particular interest, since LNV in type-I seesaw can be probed via the production of right-handed neutrinos ($\nu_R$) through $W_R^\pm$ gauge boson exchange, which leads to $\ell^\pm \ell^{\prime\pm}$ + jet signals ($\ell, \ell^\prime = e$ or $\mu$) owing to the Majorana nature of the $\nu_R$~\cite{Keung:1983uu}. However,  the current limits on $W_R^\pm$ gauge bosons, $M_{W_R^\pm} \ge 4.7$ TeV~\cite{CMS:2021dzb}, imply that $W_R^\pm$-mediated observable $L$-violation will be very challenging at the high luminosity LHC.

A high-energy muon collider~\cite{AlAli:2021let,Accettura:2023ked,InternationalMuonCollider:2025sys} offers the prospect of extending the search for LNV in the type-II seesaw model to multi-TeV scalar masses. Since muons are elementary particles, the full center-of-mass energy is available for direct $\mu^+\mu^-$ annihilation at leading order, allowing us to probe pair production of heavy scalars up to masses close to the kinematic limit of $\sqrt{s}/2$. In particular, doubly charged scalars can be copiously produced through $s$-channel $\gamma/Z$ exchange, irrespective of the smallness of their Yukawa couplings. At $\sqrt{s}=10~\mathrm{TeV}$ and an integrated luminosity of $10~\mathrm{ab}^{-1}$, leading order electroweak pair production alone yields more than $2\times10^3$ $\delta^{++}\delta^{--}$ pairs even for $m_{\delta^{\pm\pm}}=4~\mathrm{TeV}$. 

The prospects for discovering heavy neutral leptons $N$ at $\mu^+\mu^-$ colliders have been investigated in single production in association with a light neutrino~\cite{Mekala:2023diu,Kwok:2023dck,Li:2023tbx,Mikulenko:2023ezx,Cao:2024rzb}. Same-sign dilepton signatures with jets and missing energy have also been explored through single~\cite{Li:2023lkl} and
pair~\cite{Yang:2025jxc} production of heavy neutral leptons via vector boson fusion. 
Doubly charged scalars have been investigated at lepton colliders in a variety of extensions of the SM~\cite{Rizzo:1981dla,Crivellin:2018ahj,Belfkir:2023lot,Jueid:2023qcf}. In the type-II seesaw model, previous muon collider studies have considered their single production in association with two charged
leptons followed by a leptonic decay~\cite{Jia:2024wqi}, as well as pair production with both scalars decaying into charged leptons~\cite{Li:2023ksw} or both into $W$ bosons~\cite{Li:2023ksw,Maharathy:2023dtp,Frank:2026vpe}. The above searches for doubly charged scalars probe final states that conserve lepton number. In particular, the observation of a same-sign dilepton resonance alone would not establish LNV, as the leptonic decay of the doubly charged scalar is consistent with the lepton number assignment $L(\Delta)=-2$. Its decay into a pair of $W$ bosons, on the other hand, conserves lepton number for $L(\Delta)=0$. A direct test of LNV is therefore possible when both decay modes occur in the same event, $\delta^{++}\delta^{--}\to\ell^\pm\ell^{\prime\pm}W^\mp W^\mp$. With both $W$ bosons decaying hadronically, the final state carries two units of lepton number, with no neutrinos to balance the lepton number of the same-sign dilepton pair. This signature has been investigated in the type-II seesaw model at hadron colliders~\cite{Babu:2022ycv,Bolton:2024thn} but, to our knowledge, has yet to be explored at a $\mu^+\mu^-$ collider.

In this paper, we investigate the prospects for probing LNV in the type-II seesaw model at a $\sqrt{s}=10$~TeV muon collider through the process $\mu^+\mu^-\to\delta^{++}\delta^{--}\to \ell^\pm\ell^{\prime\pm}+\mathrm{jets}$, with $\ell,\ell'=e,\mu$. This process simultaneously probes the Yukawa and trilinear scalar interactions responsible for Majorana neutrino mass generation. Despite the smallness of neutrino masses, the LNV signal can be sizable, as scalar pair production proceeds predominantly through electroweak gauge interactions and the decay couplings enter the on-shell signal rate through the corresponding branching fractions. 

This paper is organized as follows. In Sec.~\ref{sec:model}, we review the type-II seesaw model and the interactions that break lepton number. We discuss the LNV signature in  Sec.~\ref{sec:lnv_signature} and present the collider analysis and the projected sensitivity in Sec.~\ref{sec:ana}. In Sec.~\ref{sec:summary}, we present our summary.

\section{Type-II Seesaw Model}
\label{sec:model}

In the type-II seesaw model, the Standard Model (SM) scalar sector is extended by a complex $SU(2)_L$ triplet $\Delta$ with hypercharge $Y=1$~\cite{Magg:1980ut,Lazarides:1980nt,Mohapatra:1980yp,Cheng:1980qt,
Schechter:1981cv}, adopting the convention $Q=T_3+Y$. The triplet couples directly to the left-handed lepton doublets, $\ell_L^T = (\nu_L^T, e_L^T)$, through the Yukawa interaction
\begin{eqnarray}
\mathcal{L}_{Y} \supset -  \ell_{L}^T \, \mathcal{C}\,Y_{\nu}\, i \sigma_2 \,\Delta \, \ell_L + \text{h.c.},
\label{eqn:lag_yuk}
\end{eqnarray}
where $Y_\nu$ is a $3 \times 3$ complex symmetric matrix in flavor space, $\mathcal{C}$ is the charge conjugation operator, and $\sigma_2$ is the second Pauli matrix. We adopt the canonical normalization for the scalar triplet
\begin{equation}
\Delta =
\begin{pmatrix}
\delta^+/\sqrt{2} & \delta^{++} \\
\delta^0 & -\delta^+/\sqrt{2}
\end{pmatrix}.
\end{equation}

After electroweak symmetry breaking, the neutral component of the scalar triplet acquires a vacuum expectation value~(VEV), $\langle\delta^0\rangle=v_\Delta/\sqrt{2}$, generating the Majorana neutrino mass matrix at tree level
\begin{equation}
M_{\nu} = \sqrt{2} Y_\nu v_\Delta.
\label{eq:neutrino_mass}
\end{equation}
The size of $v_\Delta$ is determined by the scalar potential through the trilinear interaction
\begin{equation}
\mathcal{L}_V  \supset -\,  \mu \, H^{T} \, i\sigma_2 \, \Delta^{\dagger} H + \mathrm{h.c.},
\label{eq:trilinear}
\end{equation}
yielding
\begin{equation}
v_\Delta \simeq \frac{\mu\, v_0^2}{\sqrt{2}\, M_\Delta^2}, 
\qquad 
v_0^2 + 2 v_\Delta^2 \simeq (246~\mathrm{GeV})^2,
\label{eq:induced}
\end{equation}
where $\langle H^0 \rangle = v_0/\sqrt{2}$ is the Higgs doublet VEV  and $M_\Delta$ denotes the mass of the neutral member of the Higgs triplet.

The Yukawa interaction in Eq.~\eqref{eqn:lag_yuk} and the trilinear scalar interaction in Eq.~\eqref{eq:trilinear} are both required for Majorana neutrino mass generation and lepton number violation (LNV). For $\mu=0$, lepton number is conserved upon assigning $L(\Delta)=-2$ to the scalar triplet. In contrast, for $Y_\nu=0$, lepton number is conserved for $L(\Delta)=0$. Hence, no consistent lepton number assignment for the scalar triplet exists when both interactions are present, resulting in explicit lepton number violation by two units, $|\Delta L|=2$.

Expanding Eq.~\eqref{eqn:lag_yuk}, the interactions of the neutral scalar $\delta^0$, singly charged scalar $\delta^+$, and doubly charged scalar $\delta^{++}$ read
\begin{eqnarray}
\mathcal{L}_{Y} \supset 
- \nu_L^T \, \mathcal{C} \, Y_{\nu} \,\delta^0 \, \nu_L 
+ \sqrt{2}\, \nu_L^T \, \mathcal{C} \, Y_\nu \,\delta^{+} \, e_L 
+ e_L^T \, \mathcal{C}\, Y_\nu \,\delta^{++} \, e_L 
\; + \; \mathrm{h.c.}
\label{eqn:lag_yuk_expanded}
\end{eqnarray}
Hence, the same Yukawa matrix that generates Majorana neutrino masses also determines the relative branching fractions of the doubly charged scalar into different same-sign dilepton flavors, providing a direct connection between neutrino physics and collider observables.

\section{LNV signature at a $\mu^+\mu^-$ collider}
\label{sec:lnv_signature}

Of the three Yukawa interactions in Eq.~\eqref{eqn:lag_yuk_expanded}, only the last one gives rise to a two-body decay without neutrinos in the final state. In this case, the doubly charged scalar decays into a pair of same-sign charged leptons~\cite{Akeroyd:2007zv,Garayoa:2007fw,Perez:2008zc,FileviezPerez:2008jbu,Melfo:2011nx}. The observation of a same-sign dilepton resonance alone, however, would not establish LNV, as this decay is consistent with the lepton number assignment $L(\Delta)=-2$. Indeed, if both scalars in a $\delta^{++}\delta^{--}$ pair decay leptonically, the resulting $4\ell$ final state carries vanishing total lepton number.

A direct test of LNV is possible when one scalar decays into a same-sign lepton pair and the other into a pair of $W$ bosons~\cite{Babu:2022ycv,Bolton:2024thn,Babu:2025lsk}. At a $\mu^+\mu^-$ collider, we consider the process
\begin{equation}
 \mu^+\mu^- \to \delta^{++}\delta^{--}
 \to \ell^\pm\ell^{\prime\pm} W^\mp W^\mp
 \to \ell^\pm\ell^{\prime\pm}+\mathrm{jets},
 \label{eq:lnv_signal}
\end{equation}
where $\ell,\ell'=e,\mu$. The dilepton decay probes $Y_\nu$, while the diboson decay probes the trilinear coupling $\mu$ in Eq.~\eqref{eq:trilinear} through the induced triplet VEV shown in Eq. (\ref{eq:induced}). With both $W$ bosons decaying hadronically, the two same-sign leptons carry the entire lepton number of the final state. Since the $\mu^+\mu^-$ initial state has $L=0$, this process violates lepton number by two units, $|\Delta L|=2$.
The lepton number conserving process $\delta^{++}\delta^{--}\to W^+W^+W^-W^-$ can yield the same visible signature if two same-sign $W$ bosons decay leptonically and the other two hadronically. In this case, the accompanying neutrinos balance the lepton number carried by the charged leptons. Since the neutrinos also carry away part of the parent scalar momentum, the dilepton invariant mass no longer peaks at $m_{\delta^{\pm\pm}}$.


\begin{figure}[!tb]
    \centering
    \includegraphics[width=0.45\linewidth, height=0.36\linewidth]{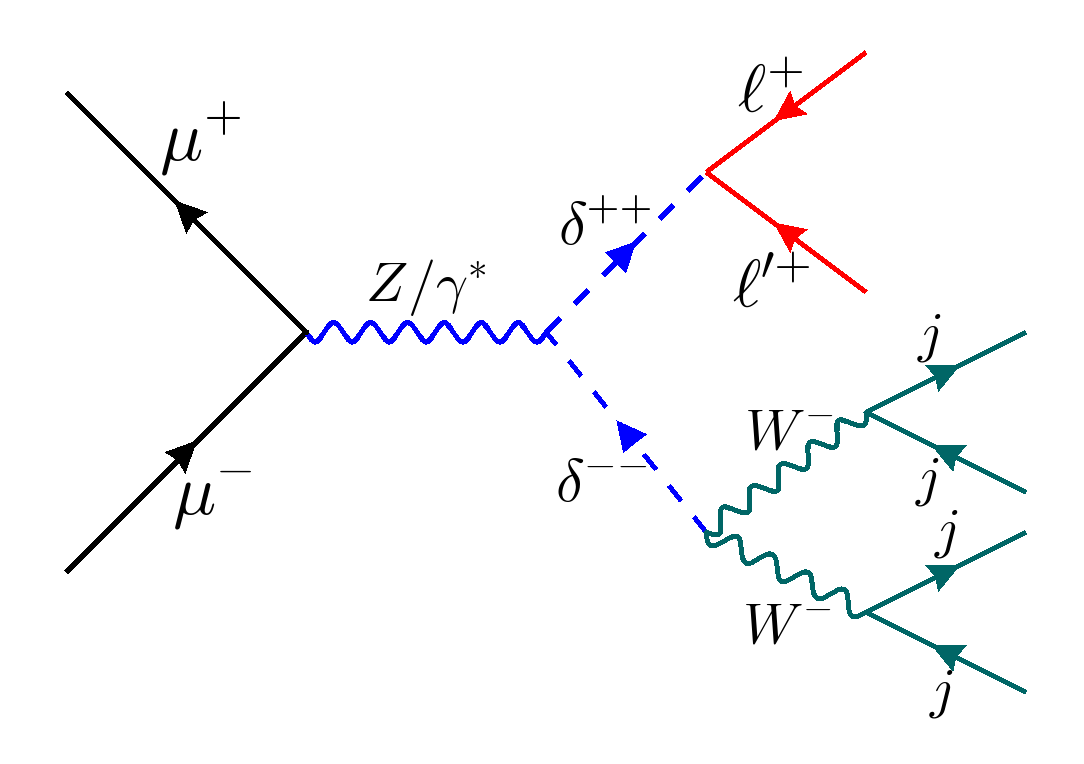}\includegraphics[width=0.45\linewidth,, height=0.36\linewidth]{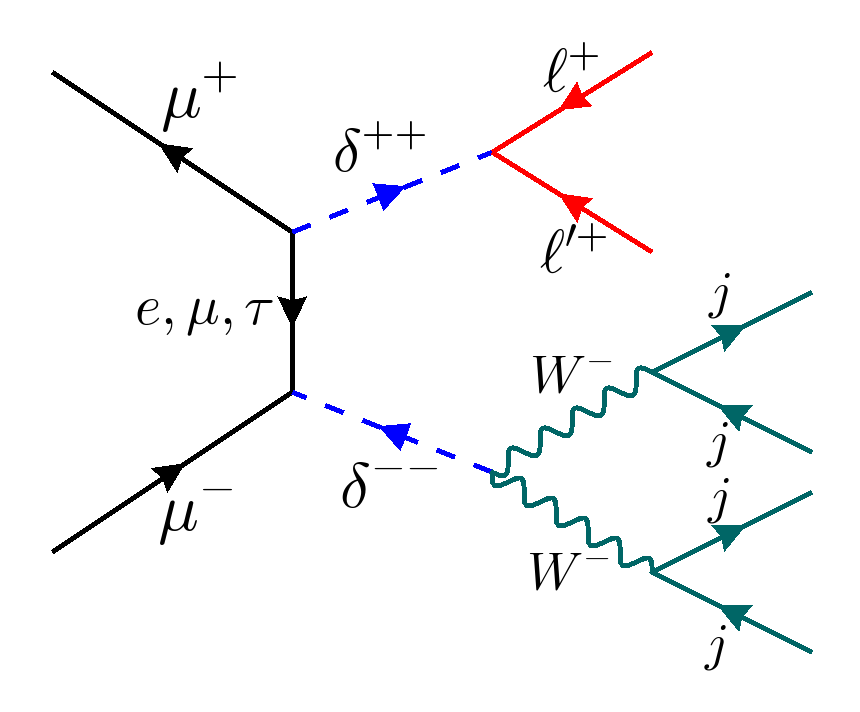}
    \caption{Representative Feynman diagrams for $\mu^+\mu^-\to\delta^{++}\delta^{--}\to
    \ell^+\ell^{\prime+}W^-W^-\to\ell^+\ell^{\prime+}+\mathrm{jets}$ through $s$-channel $\gamma/Z$ exchange (left) and $t$-channel charged-lepton exchange (right). Arrows on the lepton lines indicate lepton number flow.}
    \label{fig:feynman_diagrams_muC}
\end{figure}

As shown in Fig.~\ref{fig:feynman_diagrams_muC}, doubly charged scalar pair production proceeds through $s$-channel $\gamma/Z$ exchange and $t$-channel charged-lepton exchange. The former is governed by the electroweak gauge couplings, while the latter involves two Yukawa vertices from Eq.~\eqref{eqn:lag_yuk_expanded}. Whereas we account for the latter contributions, it only provides subleading effects for the values of $v_\Delta$ considered here. In the narrow-width approximation, the signal cross section before event selections reads
\begin{equation}
 \begin{aligned}
  \sigma_{\rm LNV}
  &= 2\,\sigma(\mu^+\mu^-\to\delta^{++}\delta^{--})\,
  \mathcal{BR}(\delta^{++}\to\ell^+\ell^{\prime+}) \\
  &\quad\times \mathcal{BR}(\delta^{--}\to W^-W^-)\,
  \big[\mathcal{BR}(W^-\to jj)\big]^2,
 \end{aligned}
 \label{eq:lnv_rate}
\end{equation}
where the dilepton branching fraction is summed over the $e^+e^+$, $e^+\mu^+$, and $\mu^+\mu^+$ final states. The factor of two accounts for the charge conjugate decay mode. Although the product of the leptonic and bosonic decay couplings is proportional to $Y_\nu v_\Delta=M_\nu/\sqrt{2}$, the LNV signal can be sizable even for sub-eV neutrino masses. Indeed, the $s$-channel production of $\delta^{++}\delta^{--}$ pairs is governed by electroweak gauge interactions, while the leptonic and bosonic decay couplings enter the signal cross section through the corresponding branching fractions.
Hence, the LNV rate is sensitive to the relative magnitude of the two partial widths, rather than their absolute scale.

\begin{figure}[!t]
    \centering
    \includegraphics[width=0.47\linewidth]{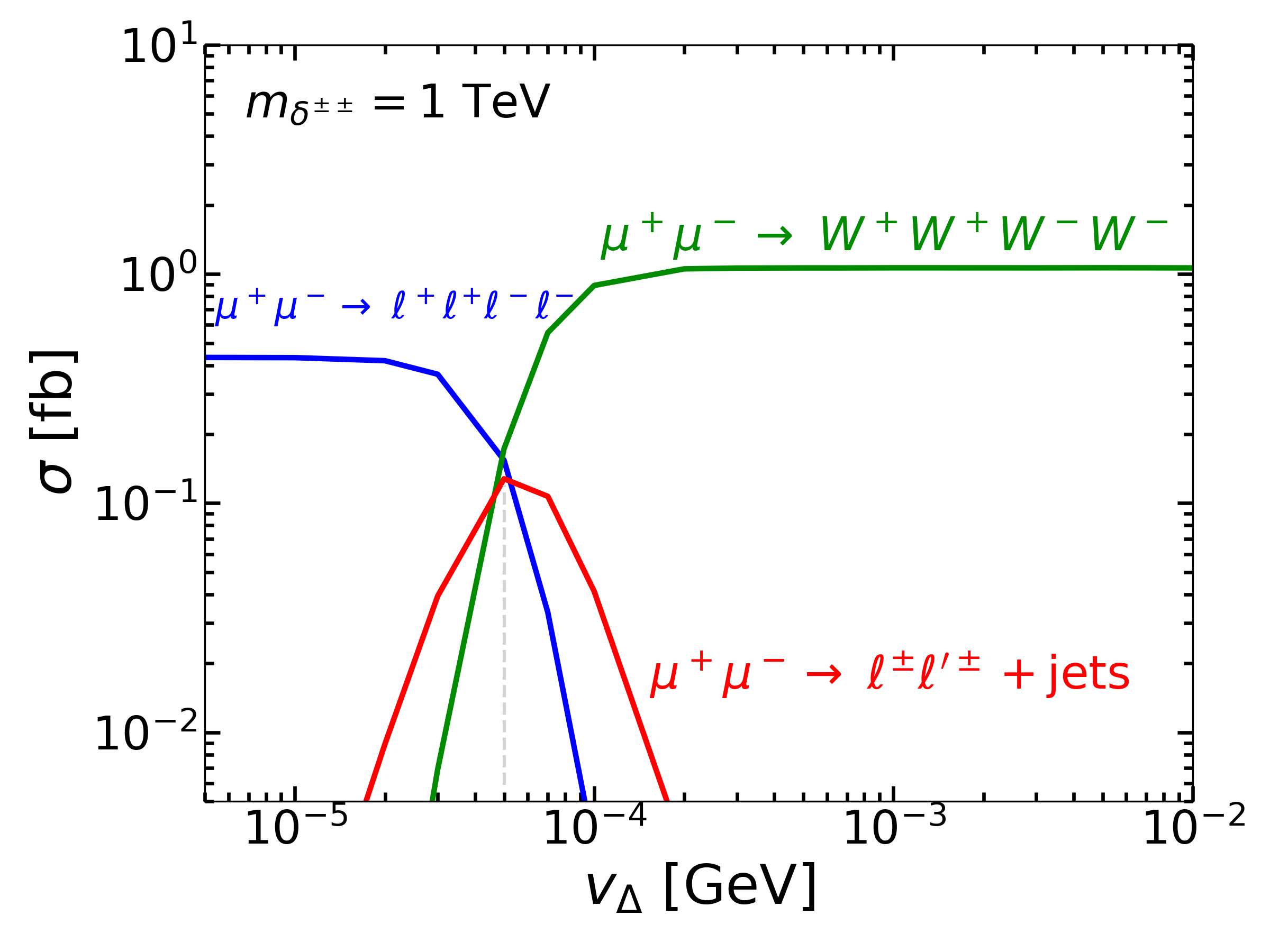}\includegraphics[width=0.47\linewidth]{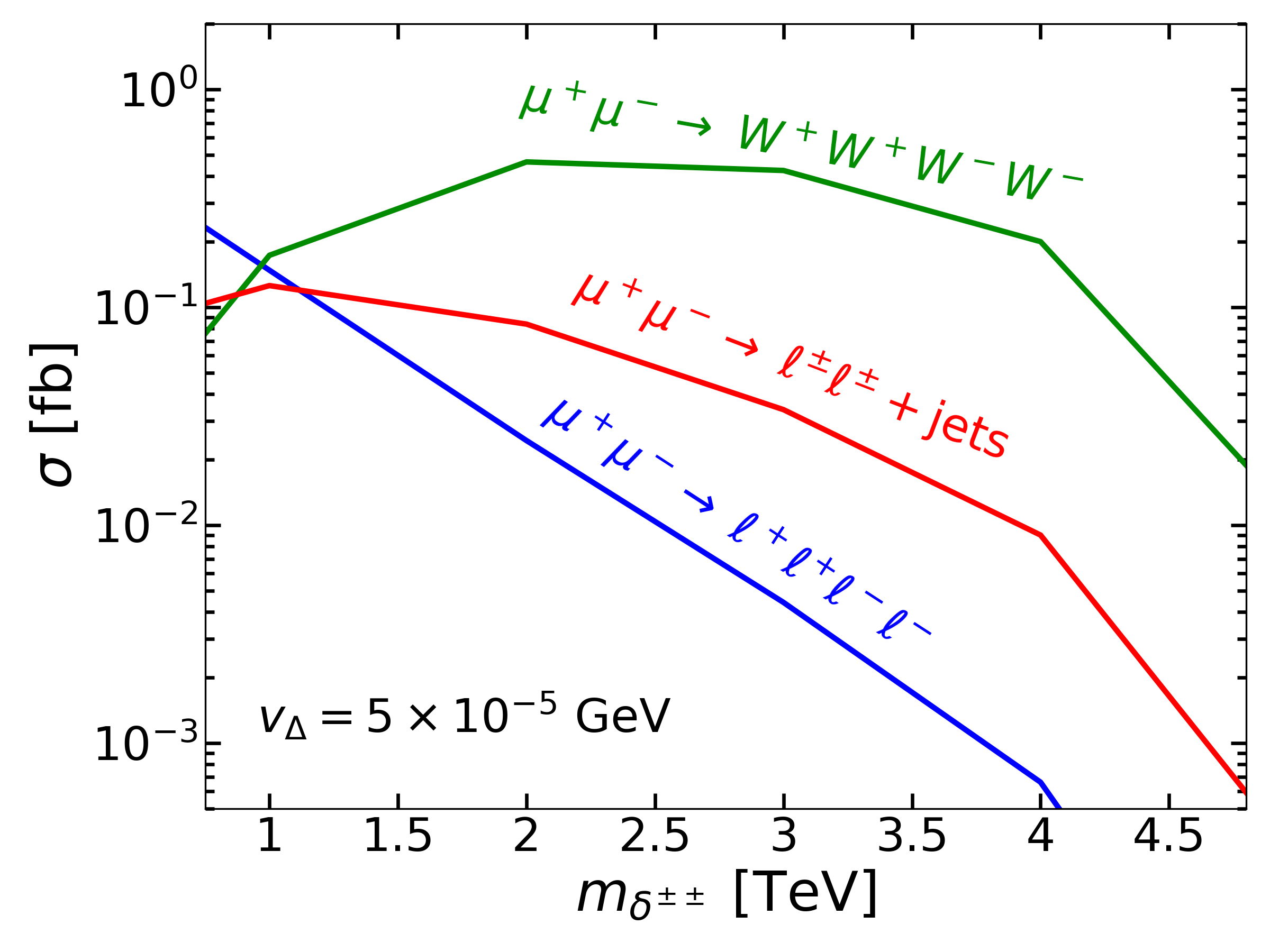}
    \caption{Cross sections for $\mu^+\mu^-\to\delta^{++}\delta^{--}$ followed by decays into $4\ell$ (blue), $\ell^\pm\ell^{\prime\pm}+\mathrm{jets}$ (red), and $4W$ (green) at $\sqrt{s}=10~\mathrm{TeV}$, with $\ell,\ell'=e,\mu$. The red curve includes the hadronic decays of both $W$ bosons, while the $4W$ rate is inclusive in the $W$ decays. We assume a degenerate triplet spectrum and vary $v_\Delta$ for $m_{\delta^{\pm\pm}}=1~\mathrm{TeV}$ (left) and the common triplet
    mass for $v_\Delta=5\times10^{-5}~\mathrm{GeV}$ (right). The results are consistent with the neutrino global fit assuming the normal mass hierarchy scenario: $m_{\nu_1} = 0.05~$eV,  and with the Majorana phases $\Phi_1 = \Phi_2 = 0$.}
    \label{fig:sigma_vdel}
\end{figure}

In Fig.~\ref{fig:sigma_vdel}, we compare the LNV signal with the lepton number conserving $4\ell$ and $4W$ channels at $\sqrt{s}=10~\mathrm{TeV}$. In the left panel, we vary $v_\Delta$ for $m_{\delta^{\pm\pm}}=1~\mathrm{TeV}$. 
For a fixed neutrino mass matrix, the dependence of the LNV signal on $v_\Delta$ can be understood from the partial widths of the doubly charged scalar. Neglecting charged lepton masses, they are~\cite{FileviezPerez:2008jbu} 
\begin{align}
\Gamma(\delta^{++}\to\ell_\alpha^+\ell_\beta^+)
=\frac{|(M_\nu)_{\alpha\beta}|^2}
{8\pi(1+\delta_{\alpha\beta})v_\Delta^2}
m_{\delta^{\pm\pm}}\,, \qquad
\Gamma(\delta^{++}\to W^+W^+)
\simeq\frac{v_\Delta^2m_{\delta^{\pm\pm}}^3}
{4\pi v_0^4}\,,
\label{eq:dpp_widths}
\end{align}
where $\alpha,\beta=e,\mu,\tau$ and we have taken $m_{\delta^{\pm\pm}}\gg m_W$ in the second expression. In this regime, the decay into longitudinally polarized $W$ bosons dominates, with $\Gamma_{TT}/\Gamma_{LL}\simeq
8(m_W/m_{\delta^{\pm\pm}})^4$. Summing over all lepton flavors, the total leptonic width reads
\begin{equation}
\Gamma_{\rm lep}
=\sum_{\alpha\leq\beta}\Gamma_{\alpha\beta}
=\frac{m_{\delta^{\pm\pm}}}{16\pi v_\Delta^2}
\mathrm{Tr}(M_\nu^\dagger M_\nu)
=\frac{m_{\delta^{\pm\pm}}}{16\pi v_\Delta^2}
\sum_{i=1}^3m_{\nu_i}^2\,.
\label{eq:dpp_leptonic_width}
\end{equation}
While the total leptonic width is independent of the neutrino mixing angles and phases, the partial width entering our signal, $\Gamma_{\ell\ell'}=\Gamma_{ee}+\Gamma_{e\mu}+\Gamma_{\mu\mu}$, retains the dependence on the flavor structure of $M_\nu$.

Since the product $\Gamma_{\ell\ell'}\Gamma_{WW}$ is independent of $v_\Delta$, the LNV signal cross section, $\sigma_{\rm LNV} \propto \Gamma_{\ell\ell'}\Gamma_{WW} / \Gamma_{\rm tot}^2$, is maximized when the total width of the doubly charged scalar, $\Gamma_{\rm tot}$, is minimized. For a degenerate triplet spectrum, this occurs when $\Gamma_{\rm lep}=\Gamma_{WW}$, corresponding to
\begin{equation}
v_\Delta\simeq v_0\left(
\frac{\sum_i m_{\nu_i}^2}{4m_{\delta^{\pm\pm}}^2}
\right)^{1/4}.
\label{eq:optimal_vdelta}
\end{equation}
For $m_{\delta^{\pm\pm}}=1~\mathrm{TeV}$ and the neutrino mass spectrum considered in our analysis, the LNV rate peaks near $v_\Delta=5\times10^{-5}~\mathrm{GeV}$, where all three channels display comparable cross sections of order $0.1~\mathrm{fb}$, as shown in the left panel of Fig.~\ref{fig:sigma_vdel}. The region of maximal sensitivity to LNV thus lies well below the upper bound on $v_\Delta$ of order $1~\mathrm{GeV}$ from electroweak precision measurements~\cite{Kanemura:2012rs}. We note that the total width of $\delta^{++}$ for $v_\Delta = 5 \times 10^{-5}$ GeV is $\Gamma_{\rm tot} \simeq  5 \times \Gamma_{\mu\mu} \simeq 1.1 \times 10^{-10}$ GeV, for which the decays into leptons and $W$ bosons are prompt. We also note that for $v_\Delta$ in this range, the Yukawa couplings of $\delta^{++}$ are of order $Y_\nu \sim 10^{-5}$, which makes the charged lepton flavor violating processes mediated by $\delta^{++}$, such as $\mu \to 3 e$, highly suppressed.

Since the total width of the doubly charged scalar is only $\Gamma_{\delta^{++}}\simeq0.11~\mathrm{eV}$ for this benchmark, it has important implications for probing LNV through resonant single production, $\mu^+\mu^+\to\delta^{++}\to W^+W^+$, at a same-sign muon collider, such as $\mu$TRISTAN~\cite{Hamada:2022mua}. For unpolarized beams and $m_{\delta^{\pm\pm}}\gg m_W$, the cross section evaluated at $\sqrt{s}=m_{\delta^{\pm\pm}}$ reads~\cite{Rodejohann:2010jh}
\begin{equation}
    \sigma_{\rm peak}\simeq
    \frac{G_F^2 |(M_\nu)_{\mu\mu}|^2}{4\pi}
    \left(\frac{m_{\delta^{\pm\pm}}}
    {\Gamma_{\delta^{++}}}\right)^2.
    \label{eq:samesign_muon}
\end{equation}
For $m_{\delta^{\pm\pm}}=1~\mathrm{TeV}$ and $|(M_\nu)_{\mu\mu}|\simeq0.06~\mathrm{eV}$, the resonant enhancement compensates for the neutrino mass suppression, yielding a sizable cross section of about $0.8~\mathrm{nb}$. However, even if the nominal center-of-mass energy is tuned precisely to the resonance, whose mass is assumed to be known precisely from the same-sign dilepton invariant mass peak, only a small fraction of the collisions occur within the scalar width. We assume uncorrelated Gaussian energy distributions for the two beams, with a relative energy spread of $R_E=0.1\%$ per beam, as considered in muon collider design studies~\cite{MuonCollider:2022glg}. At $\sqrt{s}=1~\mathrm{TeV}$, this corresponds to a spread in the center-of-mass energy of $\sigma_E=R_E\sqrt{s}/\sqrt{2}\simeq0.71~\mathrm{GeV}$.
Since $\sigma_E\gg\Gamma_{\delta^{++}}$, the convolution of the Breit-Wigner resonance with the beam-energy distribution yields
\begin{equation}
    \overline{\sigma}\simeq
    \sqrt{\frac{\pi}{8}}\,
    \frac{\Gamma_{\delta^{++}}}{\sigma_E}\,
    \sigma_{\rm peak}
    \simeq 10^{-4}~\mathrm{fb}.
    \label{eq:samesign_muon_smeared}
\end{equation}
Even for the $10~\mathrm{ab}^{-1}$ assumed in our analysis, far above the $\mu$TRISTAN projection~\cite{Hamada:2022mua}, this corresponds to at most about one event.\footnote{In the minimal type-II seesaw model, the $t$- and $u$-channel contributions
from light Majorana neutrino exchange are suppressed by $|(M_\nu)_{\mu\mu}|^2$, yielding a negligible cross section of order $10^{-20}~\mathrm{fb}$~\cite{Rodejohann:2010jh}. The same process has also been investigated in the presence of heavy Majorana neutrinos in Ref.~\cite{deLima:2024ohf}, where the active-sterile mixing is treated as a free parameter.}
In contrast, the pair production channel in Eq.~\eqref{eq:lnv_signal} proceeds through electroweak gauge interactions and requires no tuning of the collision energy. For the same benchmark and luminosity, it yields of order $10^3$ LNV events at $\sqrt{s}=10~\mathrm{TeV}$.

In the right panel of Fig.~\ref{fig:sigma_vdel}, we fix $v_\Delta=5\times10^{-5}~\mathrm{GeV}$ and vary the triplet mass. The $4W$ channel overtakes the $4\ell$ channel near $m_{\delta^{\pm\pm}}=1~\mathrm{TeV}$. For $m_{\delta^{\pm\pm}}\gg m_W$, the dilepton width grows linearly with $m_{\delta^{\pm\pm}}$, while the diboson width grows as $m_{\delta^{\pm\pm}}^3$ due to the contribution from longitudinally polarized $W$ bosons. Since the LNV signal requires only one leptonic decay, its rate falls more slowly with the triplet mass than the $4\ell$ rate. Indeed, the pair-production cross section cancels in the ratio
\begin{equation}
 \frac{\sigma_{\rm LNV}}{\sigma_{4\ell}}
 \simeq 2\,\big[\mathcal{BR}(W^-\to jj)\big]^2\,
 \frac{\Gamma(\delta^{++}\to W^+W^+)}
      {\Gamma(\delta^{++}\to\ell^+\ell^{\prime+})}
 \propto m_{\delta^{\pm\pm}}^2 ,
 \label{eq:lnv_to_4l}
\end{equation}
where the sum over lepton flavors is the same as in Eq.~\eqref{eq:lnv_rate}. All three cross sections fall rapidly as $m_{\delta^{\pm\pm}}$ approaches $\sqrt{s}/2$, where the phase space for $\delta^{++}\delta^{--}$ pair production closes.

As shown in Fig.~\ref{fig:sigma_vdel}, the LNV cross section remains of order $10^{-2}~\mathrm{fb}$ at $m_{\delta^{\pm\pm}}=4~\mathrm{TeV}$, more than an order of magnitude above the $4\ell$ rate before event selection. For on-shell pair production at leading order, both the invariant mass of the same-sign lepton pair and the recoil mass against it reconstruct $m_{\delta^{\pm\pm}}$. In the following section, we exploit this correlation to suppress the backgrounds without requiring the four quarks from the hadronic $W$ decays to be resolved as separate jets.

\section{Analysis}
\label{sec:ana}

We assess the sensitivity of a $\sqrt{s}=10~\mathrm{TeV}$ muon collider to the LNV signal $\mu^+\mu^-\to\ell^\pm\ell^{\prime\pm} +\mathrm{jets}$, with $\ell,\ell'=e,\mu$.  Signal events are generated with {\sc MadGraph5\_aMC@NLO}~\cite{Alwall:2014hca}, using the type-II seesaw \textsc{FeynRules} model implementation~\cite{Fuks:2019clu}. We simulate parton showering and hadronization effects with \textsc{Pythia8}~\cite{Sjostrand:2007gs}, and detector effects with \textsc{Delphes3}~\cite{deFavereau:2013fsa}, using the muon collider detector card. We assume a degenerate triplet spectrum and normal neutrino mass ordering, fixing the lightest neutrino mass to $m_{\nu_1} = 0.05~$eV and the Majorana phases to $\Phi_1=\Phi_2=0$. The remaining masses are obtained from $m_{\nu_i}^2=m_{\nu_1}^2+\Delta m_{i1}^2$ for $i=2,3$. Using the best-fit values from the neutrino oscillation data, $\Delta m_{21}^2 = 7.49 \times 10^{-5}~\mathrm{eV}^2$ and $\Delta m_{31}^2 = 2.513 \times 10^{-3}~\mathrm{eV}^2$~\cite{Esteban:2024eli}. This yields $\sum m_{\nu_i} \simeq 0.17~$eV, well within the recent NuFit $95\%$ confidence level global analysis, $0.058~\mathrm{eV} \lesssim \sum m_{\nu_i} \lesssim 1.2~\mathrm{eV}$~\cite{Esteban:2024eli}. 

The dominant SM backgrounds arise from $\mu^+ \mu^- \to W^+ W^- W^+ W^-$ ($4W$) and $\mu^+ \mu^- \to \ell^\pm \ \ell^{\mp} \ W^{\pm} \ W^{\mp}$ ($2\ell 2W$). In $2\ell2W$ events, one primary lepton can fail the selection, while the other forms a same-sign pair with the lepton from a $W$ decay. In $4W$ events, the two same-sign $W$ bosons can decay leptonically and the other two hadronically. The lepton number conserving processes $\mu^+\mu^-\to\delta^{++}\delta^{--}\to W^+W^+W^-W^-$ and $\mu^+ \mu^- \to\delta^{++}\delta^{--}\to \ell^\pm \ \ell'^{\pm}\tau^\mp \tau^\mp$ can also give rise to this final state. In the former, the two same-sign $W$ bosons from a $\delta^{\pm\pm}$ can decay leptonically and those from the other $\delta^{\mp\mp}$ hadronically, resulting in the same-sign dilepton plus jets signature. In the latter, the same-sign leptons originate from $\delta^{\pm\pm} \to \ell^{\pm}\ell^{\prime \pm}$, as in the signal, and the decay chain mimics the signal if both $\tau$ leptons decay hadronically and their jets pass the light-jet selection. 

For the analysis, we require exactly two same-sign charged leptons with transverse momentum $p_{T\ell}>25$~GeV and pseudorapidity $|\eta_\ell|<2.5$. Charged leptons $\ell=e,\mu$ are dressed with photons using a recombination radius of $\Delta R_{\ell\gamma}<0.2$. Events are also required to contain at least two light-flavored jets with $p_{Tj}>25$~GeV and $|\eta_j|<2.5$. Jets are reconstructed with the Valencia algorithm using a radius parameter $R=0.5$~\cite{Boronat:2014hva,Cacciari:2011ma}. We require only $N_j\geq2$, rather than four resolved jets. 

In the signal channel $\mu^+\mu^-\to\delta^{++}\delta^{--}$, each scalar is produced with energy $\sqrt{s}/2$. The two $W$ bosons from $\delta^{\pm\pm}\to W^\pm W^\pm$ thus have an average energy $\sqrt{s}/4=2.5~\mathrm{TeV}$, independently of $m_{\delta^{\pm\pm}}$. For a boosted $W$ boson decaying into two quarks with comparable transverse momenta, their angular separation is
approximately~\cite{Butterworth:2008iy}
\begin{equation}
\Delta R_{jj}\sim\frac{2m_W}{p_{T,W}}\sim\frac{8m_W}{\sqrt{s}}\simeq 0.06\,,
\end{equation}
for $W$ bosons produced in the central region. Thus, each hadronic $W$ decay is typically reconstructed as a single $R=0.4$ jet over the full mass range, motivating the inclusive requirement $N_j\geq2$. For the lightest benchmarks, the large boost of the parent scalar can also collimate the two $W$ bosons themselves. For instance, at $m_{\delta^{\pm\pm}}=750~\mathrm{GeV}$, a centrally produced scalar with an approximately symmetric decay yields $\Delta R_{WW}\sim 2m_{\delta^{\pm\pm}}/p_{T,\delta}
\sim 4m_{\delta^{\pm\pm}}/\sqrt{s}\simeq0.3$. Both hadronic $W$ decays can then be clustered into a single jet, reducing the efficiency of the $N_j\geq2$ requirement. To characterize the
hadronic system independently of the number of resolved jets, we define its inclusive four-momentum $p_{\rm had}^{\mu}=\sum_j p_j^\mu$, where the sum runs over all selected light jets, and require the corresponding invariant mass to satisfy $m_{\rm had}=\sqrt{p_{\rm had}^2}>500~\mathrm{GeV}$.

A central feature of $\delta^{++}\delta^{--}$ pair production is that the two heavy states have the same mass. We exploit this information through the recoil mass against the same-sign dilepton system. Defining
\begin{equation}
    p^\mu_{\ell\ell^\prime}=p^\mu_{\ell}+p^\mu_{\ell^\prime}\,,
\end{equation}
the recoil mass is
\begin{equation}
    m_{\rm recoil}^2=\big(p_{\mu^+}+p_{\mu^-}-p_{\ell\ell^\prime}\big)^2=s+m_{\ell\ell^\prime}^2-2\sqrt{s}\,E_{\ell\ell^\prime}\,,
    \label{eq:mrecoil}
\end{equation}
where $m_{\ell\ell^\prime}$ and $E_{\ell\ell^\prime}$ denote the invariant mass and energy of the lepton pair, and $\sqrt{s}$ denotes the center of mass energy,~$\sqrt{s} = 10~$TeV. 
For on-shell $\delta^{++}\delta^{--}$ production, the Born-level relation $E_{\ell\ell'}=\sqrt{s}/2$ implies $m_{\rm recoil}=m_{\ell\ell'}=m_{\delta^{\pm\pm}}$. To quantify departures from this relation, we define the dimensionless mass asymmetry
\begin{equation}
    A_m=\frac{m_{\rm recoil}-m_{\ell\ell'}}
             {m_{\rm recoil}+m_{\ell\ell'}}
        =\frac{s-2\sqrt{s}\,E_{\ell\ell'}}
              {(m_{\rm recoil}+m_{\ell\ell'})^2}\,.
    \label{eq:mass_asymmetry}
\end{equation}
The second equality makes explicit that $A_m=0$ selects $E_{\ell\ell'}=\sqrt{s}/2$, independently of $m_{\delta^{\pm\pm}}$. We can thus select events close to the diagonal in the $(m_{\ell\ell'},m_{\rm recoil})$ plane without imposing a mass window on $m_{\ell\ell'}$.

\begin{figure}
    \centering
    \includegraphics[width=0.32\linewidth]{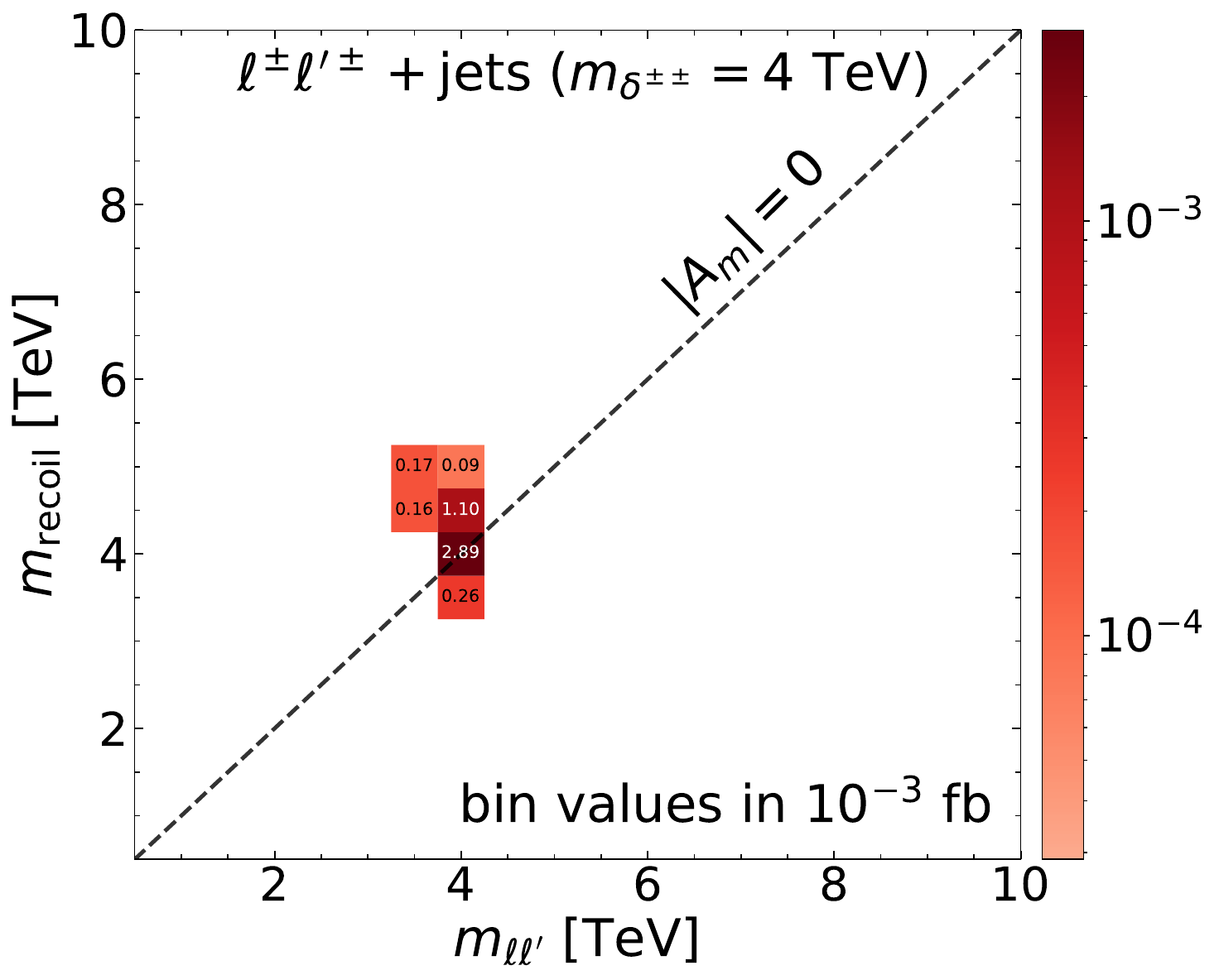}\includegraphics[width=0.32\linewidth]{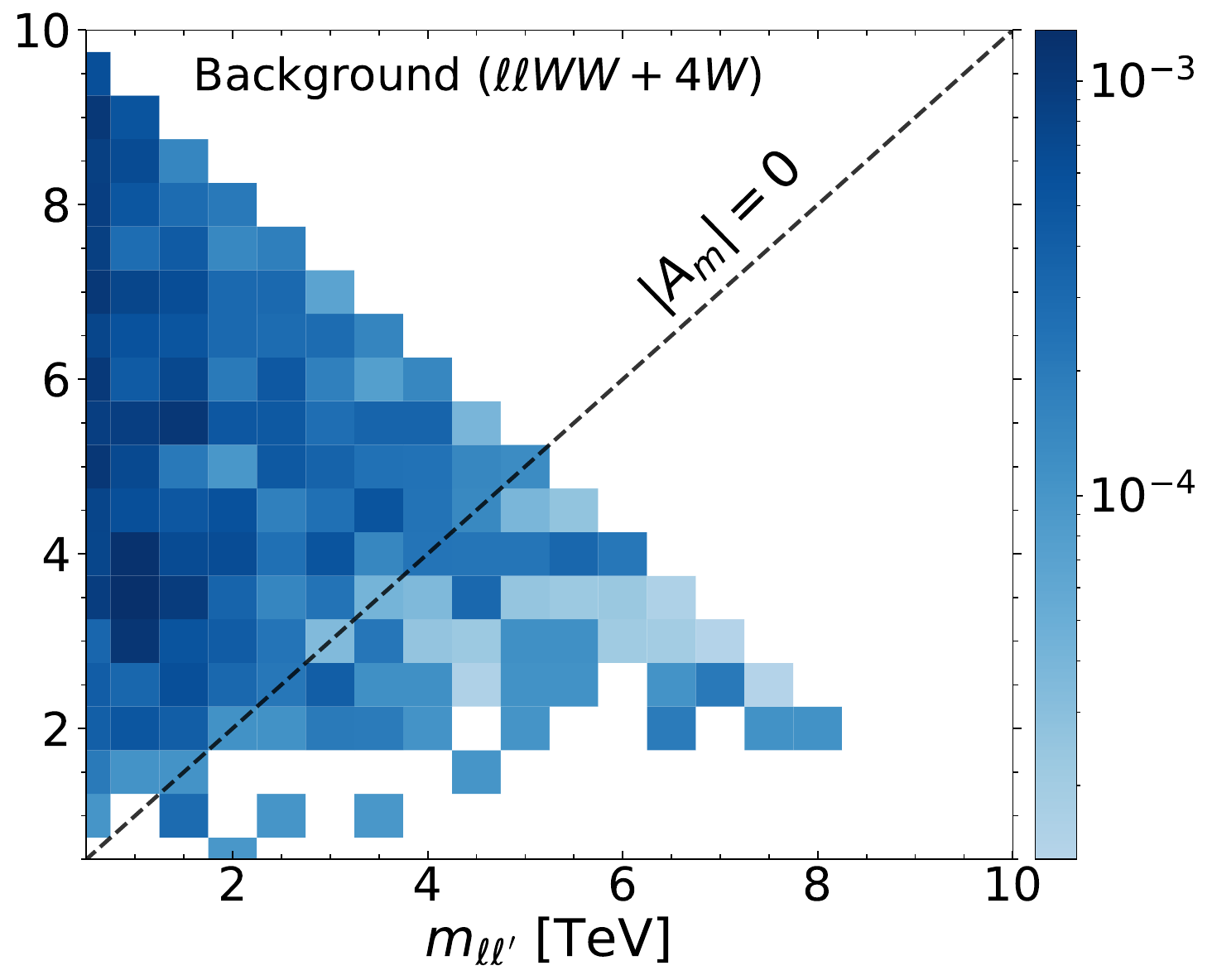}\includegraphics[width=0.32\linewidth]{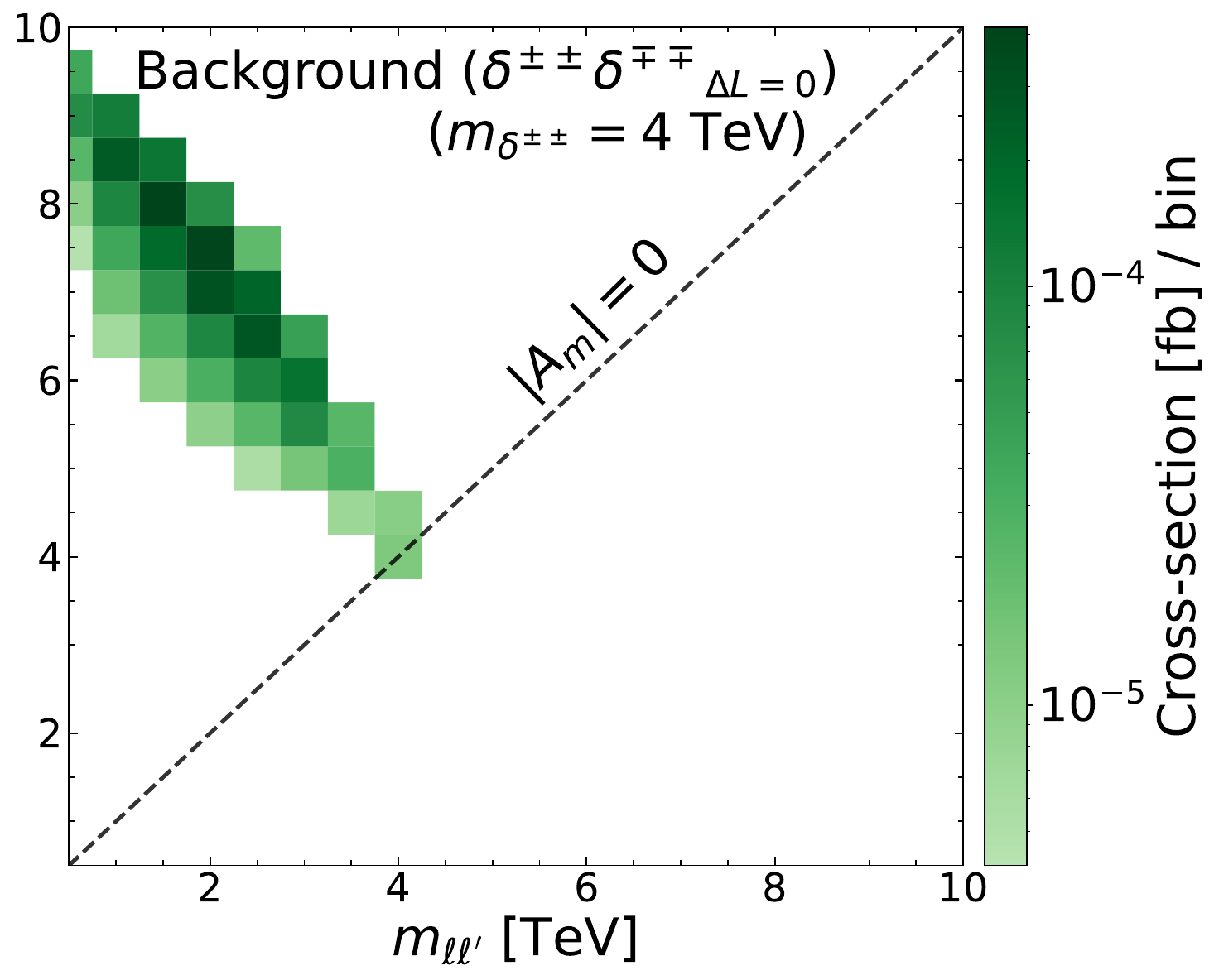}
    \caption{Cross section distribution in the $(m_{\ell\ell'},m_{\rm recoil})$ plane for the signal with $m_{\delta^{\pm\pm}}=4$~TeV (left), combined SM $2\ell2W$ and $4W$ backgrounds (center), and lepton number conserving $\delta^{\pm\pm}\delta^{\mp\mp} \to 2\ell2\tau$ and $4W$ backgrounds~(right) at the $\sqrt{s}=10$~TeV muon collider, after basic event selection including $m_{\rm had} > 500~$GeV and before imposing the requirement on $|A_m|$. The color palette represents the cross section~(in fb) per bin of size 500~GeV $\times$ 500~GeV. We display bins containing at least $1\%$ of the maximum bin content in each
    panel. The numbers in the left panel are in units of $10^{-3}~\mathrm{fb}$. The dashed line denotes $A_m=0$.}
    \label{fig:mll-mrecoil}
\end{figure}

In Fig.~\ref{fig:mll-mrecoil}, we illustrate this correlation after the basic selection, including $m_{\rm had}>500~\mathrm{GeV}$. For $m_{\delta^{\pm\pm}}=4~\mathrm{TeV}$, the signal peaks near $m_{\ell\ell'}=m_{\rm recoil}=4~\mathrm{TeV}$, with a narrow tail extending above the diagonal. Final state photons radiated outside the lepton dressing cones contribute to this tail by lowering $m_{\ell\ell'}$ and increasing $m_{\rm recoil}$.
In the SM backgrounds, the two same-sign leptons originate from different parents and their combined energy is not fixed. These events populate a broader region of the plane, favoring smaller $m_{\ell\ell'}$ and larger $m_{\rm recoil}$. 

For the two lepton number conserving channels involving $\delta^{++}\delta^{--}$ pairs, the behavior of $A_m$ depends on which scalar decay produces the neutrinos. In $\delta^{++}\delta^{--}\to 4W$, the two same-sign leptons from the $W$ decays carry a combined energy $E_{\ell\ell'}=\sqrt{s}/2-E_{\nu\nu}$, where $E_{\nu\nu}$ is the energy of the accompanying neutrino pair. Hence, it favors $A_m>0$. In $\delta^{++}\delta^{--}\to
\ell^\pm\ell^{\prime\pm}\tau^\mp\tau^\mp$, the neutrinos from the hadronic $\tau$ decays are part of the recoiling system. If both $\tau$ jets pass the light-jet selection, this channel retains the same dilepton resonance and the same Born-level relation $A_m=0$ as the LNV signal.\footnote{At fixed $v_\Delta$ and for $m_{\delta^{\pm\pm}}\gg m_W$, the rates of the $4W$ and $\ell^\pm\ell^{\prime\pm}\tau^\mp\tau^\mp$ channels relative to the LNV signal scale before cuts as $m_{\delta^{\pm\pm}}^2$ and $1/m_{\delta^{\pm\pm}}^2$, respectively. This follows from the mass dependence of the diboson and dilepton partial widths.}

\begin{table}[!t]
     \centering
     \setlength{\aboverulesep}{0pt}
     \setlength{\belowrulesep}{0pt}
     \setlength{\tabcolsep}{5pt}
     \renewcommand{\arraystretch}{1.15}
     \begin{tabular}{|c|c|ccc|ccc|ccc|} \hline
        \multicolumn{2}{|c|}{$\sigma$ [$10^{-4}$ fb]}  &  \multicolumn{3}{c|}{$N_{\ell} = 2$, $N_j \geq 2$} & \multicolumn{3}{c|}{$m_{\textrm{had}} > 500~$GeV} & \multicolumn{3}{c|}{$|A_m| < 0.2$} \\ \hline  
        \multicolumn{2}{|c|}{SM $2\ell \, 2W$}  & \multicolumn{3}{c|}{5403} & \multicolumn{3}{c|}{455}  & \multicolumn{3}{c|}{65} \\
        \multicolumn{2}{|c|}{SM $4W$} & \multicolumn{3}{c|}{115} & \multicolumn{3}{c|}{91}  & \multicolumn{3}{c|}{9.8} \\ \hline 
         \multicolumn{2}{|c|}{} & \multicolumn{2}{c}{$\Delta L=0$} & $|\Delta L|=2$ & \multicolumn{2}{c}{$\Delta L=0$} & $|\Delta L|=2$ & \multicolumn{2}{c}{$\Delta L=0$} & $|\Delta L|=2$ \\
         \cmidrule(lr){3-4} \cmidrule(lr){5-5} \cmidrule(lr){6-7} \cmidrule(lr){8-8} \cmidrule(lr){9-10} \cmidrule(lr){11-11}
         \multicolumn{2}{|c|}{$\delta^{\pm\pm}\delta^{\mp\mp} \to $} & $2\ell 2\tau$ & $4W$ & Signal & $2\ell 2\tau$ & $4W$ & Signal & $2\ell 2\tau$ & $4W$ & Signal \\ \hline 
        \multirow{9}{*}{\rotatebox[origin=c]{90}{$m_{\delta^{\pm\pm}}$~[TeV]}} & 0.75 & 175 & 8.9 & 394 & 117 & 7.9 & 354 & \multicolumn{3}{c|}{(not applied)} \\  
        & 1 & 126 & 27 & 619 & 83 & 25 & 574 & \multicolumn{3}{c|}{(not applied)} \\ 
        & 1.5 & 56 & 72 & 673 & 36 & 67 & 633 & 9.3 & 0.01 & 280\\   
        & 2 & 22 & 91 & 513 & 14 & 86 & 483 & 6.1 & 0.02 & 304\\   
        & 2.5 & 9.0 & 92 & 331 & 5.9 & 87 & 314 & 3.6 & 0.06 & 245 \\   
        & 3 & 3.7 & 80 & 199 & 2.4 & 76 & 190 & 1.8 & 0.12 & 168 \\   
        & 3.5 & 1.5 & 60 & 110 & 0.95 & 57 & 105 & 0.8 & 0.19 & 98 \\   
        & 4 & 0.52 & 36 & 51 & 0.33 & 34 & 49 & 0.29 & 0.24 & 47 \\   
        & 4.5 & 0.12 & 14 & 15 & 0.08 & 13 & 15 & 0.07 & 0.17 & 14 \\   
        & 4.8 & 0.02 & 3.3 & 3.2 & 0.01 & 3.2 & 3.1 & 0.01 & 0.06 & 3.0 \\  \hline 
     \end{tabular}
     \caption{Leading order cross sections in units of $10^{-4}$ fb after successive cuts for the two SM backgrounds, the two lepton number conserving backgrounds, and the LNV signal at $\sqrt{s}=10~\mathrm{TeV}$. The signal assumes $v_\Delta=5\times10^{-5}~\mathrm{GeV}$. The last column, $|A_m| < 0.2$, with sub-columns for the two lepton number conserving backgrounds and the signal, applies only for mass hypotheses above $1~\mathrm{TeV}$.}
     \label{tab:cut_flow}
 \end{table}

To select events near the diagonal in Fig.~\ref{fig:mll-mrecoil}, we require $|A_m|<0.2$. We omit this cut for the two lightest benchmarks, $m_{\delta^{\pm\pm}}=0.75$ and $1~\mathrm{TeV}$,
for which it would reject more than $80\%$ of the signal events passing the basic selection. The full event selection is
\begin{equation}
    \begin{array}{@{}lll@{}}
        N_\ell=2~\text{same-sign leptons},\quad &
        p_{T\ell}>25~\mathrm{GeV},\quad & |\eta_\ell|<2.5\,,\\
        N_j\geq2, & p_{Tj}>25~\mathrm{GeV}, & |\eta_j|<2.5\,,\\
        m_{\rm had}>500~\mathrm{GeV}, &
        \multicolumn{2}{l}{|A_m|<0.2\quad(m_{\delta^{\pm\pm}}>1~\mathrm{TeV})\,.}
    \end{array}
    \label{eq:full_event_selection}
\end{equation}
As shown in Table~\ref{tab:cut_flow}, the $m_{\rm had}$ cut reduces the $2\ell 2W$ background by a factor of about 10, bringing it closer to the $4W$ background. The subsequent cut on $|A_m|$ rejects $86\%$ of the remaining SM background. At $4~\mathrm{TeV}$, this cut alone increases the ratio of the signal to the two SM backgrounds from $0.09$ to $0.63$. 

\begin{figure}[!t]
    \centering
    \includegraphics[width=0.6\linewidth]{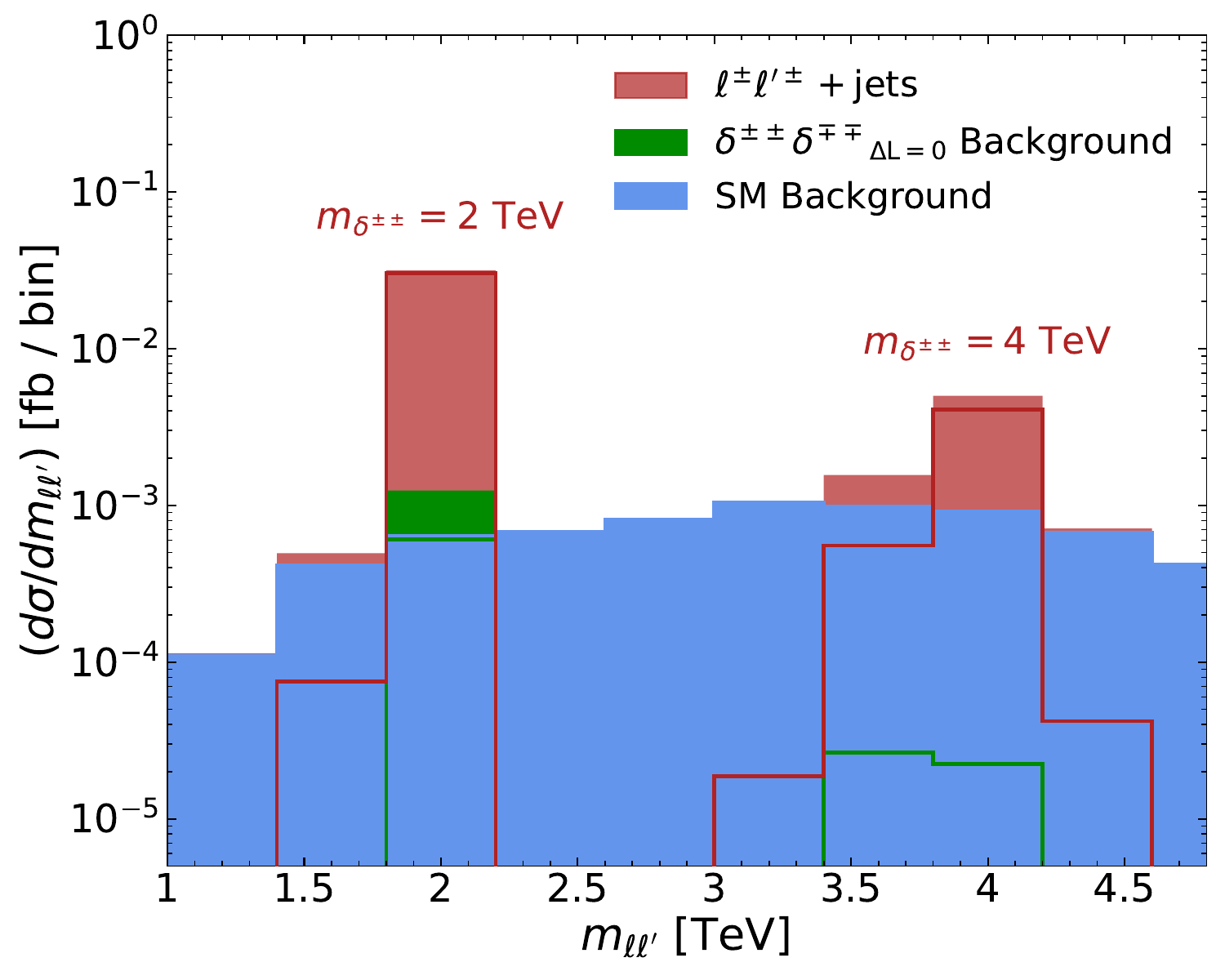}
    \caption{Same-sign dilepton invariant mass distribution after the selection in Eq.~\eqref{eq:full_event_selection} at $\sqrt{s}=10~\mathrm{TeV}$. The lepton number conserving backgrounds for $m_{\delta^{\pm\pm}}=2$ and $4~\mathrm{TeV}$~(green) are stacked on the SM background~(blue), and the signal~(red) is stacked on top of both. The red and green solid lines show the signals and the lepton number conserving backgrounds alone, respectively.}
    \label{fig:mll_distributions}
\end{figure}

\begin{figure}[!t]
    \centering
    \includegraphics[width=0.6\linewidth]{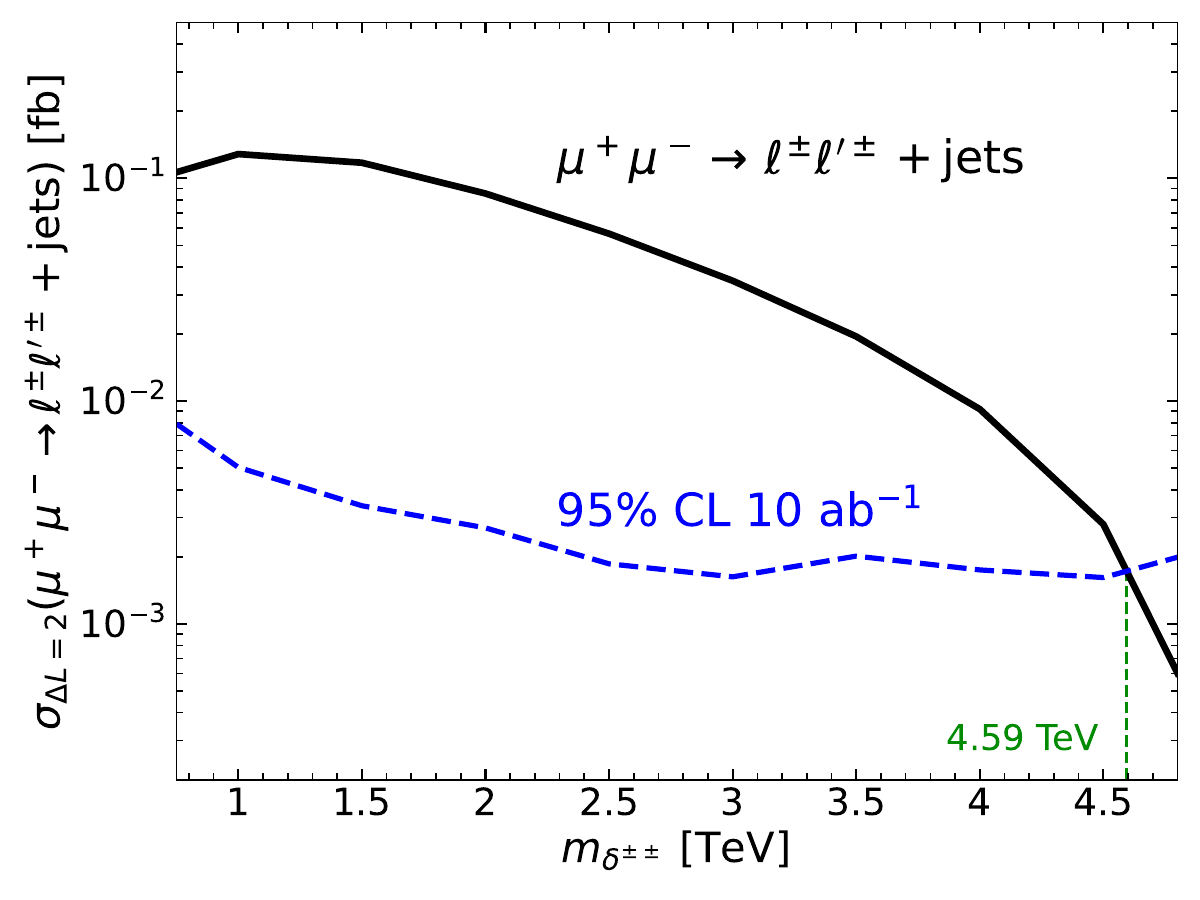}
    \caption{Cross section for the LNV signal $\mu^+\mu^-\to\ell^\pm\ell^{\prime\pm}+\mathrm{jets}$ (solid black) and the expected $95\%$ CL upper limit (dashed blue) as functions of the doubly charged scalar mass $m_{\delta^{\pm\pm}}$ at $\sqrt{s}=10~\mathrm{TeV}$ with an integrated luminosity of $\mathcal{L}=10~\mathrm{ab}^{-1}$. The signal prediction assumes a degenerate triplet spectrum, $v_\Delta=5\times10^{-5}~\mathrm{GeV}$, and normal neutrino mass ordering. The vertical dashed line marks the projected exclusion reach of $m_{\delta^{\pm\pm}}\simeq4.59~\mathrm{TeV}$.}
    \label{fig:limits}
\end{figure}

While $A_m$ tests the equality of the two scalar masses, $m_{\ell\ell'}$ reconstructs their common value. Fig.~\ref{fig:mll_distributions} shows the $m_{\ell\ell'}$ distribution after the full selection for $m_{\delta^{\pm\pm}}=2$ and $4~\mathrm{TeV}$. In both cases, the signal displays a narrow peak over a smooth SM continuum. We exploit the shape of the $m_{\ell\ell'}$ spectrum in a binned log-likelihood analysis and derive the expected $95\%$~CL upper limit on $\sigma_{\rm LNV}$ using the $\mathrm{CL}_s$ method~\cite{ALRead2002}. In Fig.~\ref{fig:limits}, we  compare the projected limit at $\sqrt{s}=10~\mathrm{TeV}$ and $\mathcal{L}=10~\mathrm{ab}^{-1}$ for $v_\Delta=5\times10^{-5}~\mathrm{GeV}$. Both cross sections are defined before event selection. From the intersection of the two curves, we obtain an expected $95\%$ CL exclusion reach of $m_{\delta^{\pm\pm}}\simeq4.59~\mathrm{TeV}$ for this benchmark, about $92\%$ of the kinematic limit. This projection assumes a fixed collision energy. 

\begin{figure}[!t]
    \centering
    \includegraphics[width=0.65\linewidth]{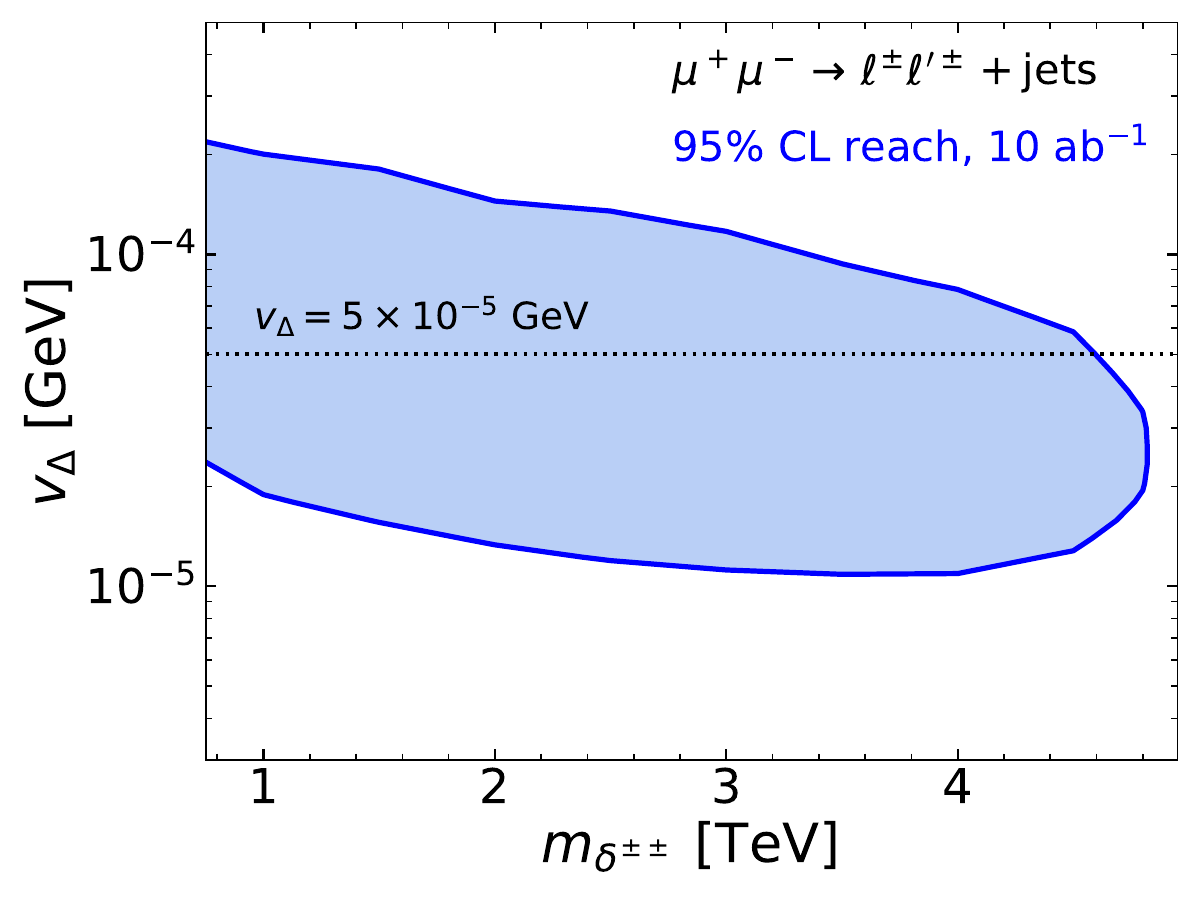}
    \caption{Projected $95\%$ confidence level reach in the $(m_{\delta^{\pm\pm}},v_\Delta)$ plane for the LNV process $\mu^+\mu^-\to\ell^\pm\ell^{\prime\pm}+\mathrm{jets}$ at $\sqrt{s}=10$~TeV with $\mathcal{L}=10~\mathrm{ab}^{-1}$. The region enclosed by the curve can be probed for normal ordering with $m_{\nu_1}=0.05$~eV. The horizontal line indicates the value of $v_\Delta$ used in Fig.~\ref{fig:limits}, which maximizes the LNV signal for $m_{\delta^{\pm\pm}}\simeq 1$~TeV.}
    \label{fig:reach_plane}
\end{figure}

The choice $v_\Delta=5\times10^{-5}$~GeV maximizes the LNV rate for $m_{\delta^{\pm\pm}}\simeq1$~TeV. However, the optimal VEV decreases with the scalar mass. At fixed $v_\Delta$, the leptonic branching ratio is suppressed as $1/m_{\delta^{\pm\pm}}^{2}$ for heavy scalars, and the reach quoted above is not the maximal one. In Fig.~\ref{fig:reach_plane}, we present the projected 95\% CL exclusion region in the $(m_{\delta^{\pm\pm}},v_\Delta)$ plane.
For $m_{\nu_1}=0.05$~eV, the muon collider covers the range $10^{-5}~\mathrm{GeV}\lesssim v_\Delta\lesssim 10^{-4} $~GeV at $m_{\delta^{\pm\pm}}=3$~TeV and reaches $m_{\delta^{\pm\pm}}\simeq 4.8$~TeV at $v_\Delta\simeq 3\times10^{-5}$~GeV.

\section{Summary}
\label{sec:summary}

Neutrino oscillation experiments have firmly established that neutrinos have nonzero masses, but leave open the question of whether they are Dirac or Majorana particles. The observation of lepton number violation (LNV) by two units would provide compelling evidence for the Majorana nature of neutrinos~\cite{Babu:2022ycv,Bolton:2024thn}. In the type-II seesaw model, Majorana neutrino masses arise from the simultaneous presence of the Yukawa interaction of the scalar triplet with the lepton doublets and its trilinear interaction with the Higgs doublet. Each interaction separately admits a consistent lepton number assignment for the triplet. Accordingly, the conventional $4\ell$ and $4W$ searches for doubly charged scalars probe final states that conserve lepton number. A direct test of LNV is possible when the leptonic and bosonic decay modes occur in the same event.

In this work, we have investigated the prospects for probing LNV at a $\sqrt{s}=10~\mathrm{TeV}$ muon collider through the process $\mu^+\mu^-\to\delta^{++}\delta^{--}\to \ell^\pm\ell^{\prime\pm}W^\mp W^\mp$, with $\ell,\ell'=e,\mu$ and both $W$ bosons decaying hadronically. Although the product of the leptonic and bosonic decay couplings is proportional to the neutrino mass matrix, the LNV signal can be sizable even for sub-eV neutrino masses. On-shell scalar pair production proceeds predominantly through electroweak gauge interactions, while the decay couplings enter the signal rate through the corresponding branching fractions. Interestingly, for fixed $v_\Delta$, the LNV channel becomes increasingly competitive with the $4\ell$ channel at large scalar masses. Owing to the contribution from longitudinally polarized $W$ bosons, the ratio of the two cross sections grows as $\sigma_{\rm LNV}/\sigma_{4\ell}\propto m_{\delta^{\pm\pm}}^2$ for $m_{\delta^{\pm\pm}}\gg m_W$.

Through a binned log-likelihood analysis of the dilepton invariant mass distribution, we find that a $\sqrt{s}=10~\mathrm{TeV}$ muon collider with an integrated luminosity of $10~\mathrm{ab}^{-1}$ can probe the LNV signal at $95\%$ CL up to $m_{\delta^{\pm\pm}}\simeq4.59~\mathrm{TeV}$ for $v_\Delta=5\times10^{-5}~\mathrm{GeV}$, assuming normal neutrino mass ordering and $m_{\nu_1}=0.05~\mathrm{eV}$. The LNV rate is largest when the total leptonic and diboson partial widths are comparable, a condition realized at progressively smaller values of $v_\Delta$ as the triplet mass increases. For $m_{\delta^{\pm\pm}}=3~\mathrm{TeV}$, we obtain sensitivity to $\mathrm{10^{-5}}~\mathrm{GeV}\lesssim v_\Delta\lesssim \mathrm{10^{-4}}~\mathrm{GeV}$, with a maximal mass reach of $m_{\delta^{\pm\pm}}\simeq\mathrm{4.8}~\mathrm{TeV}$ at $v_\Delta\simeq\mathrm{3}\times10^{-5}~\mathrm{GeV}$. The LNV search thus complements the conventional $4\ell$ and $4W$ searches, which favor smaller and larger values of $v_\Delta$, respectively.

Our results demonstrate that a high-energy muon collider can directly probe the interactions responsible for Majorana neutrino mass generation in the type-II seesaw. The sensitivity to lepton number violation extends from the sub-TeV regime accessible at the HL-LHC~\cite{Babu:2022ycv} to multi-TeV scalar masses near the kinematic limit for doubly charged scalar pair production.

\section*{Acknowledgments}
The work of KSB and DG is supported by the U.S. Department of Energy under grant number DE-SC0016013. RKB thanks Ipsita Saha for useful discussions on lepton collider detector simulations. RKB acknowledges the use of iDark computing cluster at Kavli Institute for the Physics and Mathematics of the Universe~(Kavli IPMU), The University of Tokyo, and National Supercomputing Mission (NSM) for providing computing resources of ‘PARAM RUDRA’ at IIT Madras, which is implemented by C-DAC and supported by the Ministry of Electronics and Information Technology (MeitY) and Department of Science and Technology (DST), Government of India.


\begin{thebibliography}{10}

\bibitem{Ma:1998dn}
E.~Ma, \emph{{Pathways to naturally small neutrino masses}},
  \href{https://doi.org/10.1103/PhysRevLett.81.1171}{\emph{Phys. Rev. Lett.}
  {\bfseries 81} (1998) 1171}
  [\href{https://arxiv.org/abs/hep-ph/9805219}{{\ttfamily hep-ph/9805219}}].

\bibitem{Minkowski:1977sc}
P.~Minkowski, \emph{{$\mu \to e\gamma$ at a Rate of One Out of $10^{9}$ Muon
  Decays?}}, \href{https://doi.org/10.1016/0370-2693(77)90435-X}{\emph{Phys.
  Lett. B} {\bfseries 67} (1977) 421}.

\bibitem{Yanagida:1979as}
T.~Yanagida, \emph{{Horizontal gauge symmetry and masses of neutrinos}},  in
  \emph{Workshop on the Unified Theory and the Baryon Number of the Universe},
  pp.~95--99, 1979.

\bibitem{GellMann:1979ss}
M.~Gell-Mann, P.~Ramond and R.~Slansky, \emph{{Complex Spinors and Unified
  Theories}},  in \emph{Supergravity}, pp.~315--321, 1979
  [\href{https://arxiv.org/abs/1306.4669}{{\ttfamily 1306.4669}}].

\bibitem{Mohapatra:1979ia}
R.N.~Mohapatra and G.~Senjanovic, \emph{{Neutrino Mass and Spontaneous Parity
  Nonconservation}},
  \href{https://doi.org/10.1103/PhysRevLett.44.912}{\emph{Phys. Rev. Lett.}
  {\bfseries 44} (1980) 912}.

\bibitem{Magg:1980ut}
M.~Magg and C.~Wetterich, \emph{{Neutrino Mass Problem and Gauge Hierarchy}},
  \href{https://doi.org/10.1016/0370-2693(80)90825-4}{\emph{Phys. Lett. B}
  {\bfseries 94} (1980) 61}.

\bibitem{Lazarides:1980nt}
G.~Lazarides, Q.~Shafi and C.~Wetterich, \emph{{Proton Lifetime and Fermion
  Masses in an SO(10) Model}},
  \href{https://doi.org/10.1016/0550-3213(81)90354-0}{\emph{Nucl. Phys. B}
  {\bfseries 181} (1981) 287}.

\bibitem{Mohapatra:1980yp}
R.N.~Mohapatra and G.~Senjanovic, \emph{{Neutrino Masses and Mixings in Gauge
  Models with Spontaneous Parity Violation}},
  \href{https://doi.org/10.1103/PhysRevD.23.165}{\emph{Phys. Rev. D} {\bfseries
  23} (1981) 165}.

\bibitem{Cheng:1980qt}
T.~Cheng and L.-F.~Li, \emph{{Neutrino Masses, Mixings and Oscillations in
  SU(2) x U(1) Models of Electroweak Interactions}},
  \href{https://doi.org/10.1103/PhysRevD.22.2860}{\emph{Phys. Rev. D}
  {\bfseries 22} (1980) 2860}.

\bibitem{Schechter:1981cv}
J.~Schechter and J.W.F.~Valle, \emph{{Neutrino Decay and Spontaneous Violation
  of Lepton Number}},
  \href{https://doi.org/10.1103/PhysRevD.25.774}{\emph{Phys. Rev. D} {\bfseries
  25} (1982) 774}.

\bibitem{Foot:1988aq}
R.~Foot, H.~Lew, X.G.~He and G.C.~Joshi, \emph{{Seesaw Neutrino Masses Induced
  by a Triplet of Leptons}}, \href{https://doi.org/10.1007/BF01415558}{\emph{Z.
  Phys. C} {\bfseries 44} (1989) 441}.

\bibitem{Zee:1980ai}
A.~Zee, \emph{{A Theory of Lepton Number Violation, Neutrino Majorana Mass, and
  Oscillation}},
  \href{https://doi.org/10.1016/0370-2693(80)90349-4}{\emph{Phys. Lett. B}
  {\bfseries 93} (1980) 389}.

\bibitem{Ma:2006km}
E.~Ma, \emph{{Verifiable Radiative Seesaw Mechanism of Neutrino Mass and Dark
  Matter}}, \href{https://doi.org/10.1103/PhysRevD.73.077301}{\emph{Phys. Rev.
  D} {\bfseries 73} (2006) 077301}
  [\href{https://arxiv.org/abs/hep-ph/0601225}{{\ttfamily hep-ph/0601225}}].

\bibitem{Zee:1985id}
A.~Zee, \emph{{Quantum Numbers of Majorana Neutrino Masses}},
  \href{https://doi.org/10.1016/0550-3213(86)90475-X}{\emph{Nucl. Phys. B}
  {\bfseries 264} (1986) 99}.

\bibitem{Babu:1988ki}
K.S.~Babu, \emph{{Model of 'Calculable' Majorana Neutrino Masses}},
  \href{https://doi.org/10.1016/0370-2693(88)91584-5}{\emph{Phys. Lett. B}
  {\bfseries 203} (1988) 132}.

\bibitem{Krauss:2002px}
L.M.~Krauss, S.~Nasri and M.~Trodden, \emph{{A Model for neutrino masses and
  dark matter}}, \href{https://doi.org/10.1103/PhysRevD.67.085002}{\emph{Phys.
  Rev. D} {\bfseries 67} (2003) 085002}
  [\href{https://arxiv.org/abs/hep-ph/0210389}{{\ttfamily hep-ph/0210389}}].

\bibitem{Cai:2017mow}
Y.~Cai, T.~Han, T.~Li and R.~Ruiz, \emph{{Lepton Number Violation: Seesaw
  Models and Their Collider Tests}},
  \href{https://doi.org/10.3389/fphy.2018.00040}{\emph{Front. in Phys.}
  {\bfseries 6} (2018) 40} [\href{https://arxiv.org/abs/1711.02180}{{\ttfamily
  1711.02180}}].

\bibitem{Babu:2019mfe}
K.S.~Babu, P.S.B.~Dev, S.~Jana and A.~Thapa, \emph{{Non-Standard Interactions
  in Radiative Neutrino Mass Models}},
  \href{https://doi.org/10.1007/JHEP03(2020)006}{\emph{JHEP} {\bfseries 03}
  (2020) 006} [\href{https://arxiv.org/abs/1907.09498}{{\ttfamily
  1907.09498}}].

\bibitem{Han:2007bk}
T.~Han, B.~Mukhopadhyaya, Z.~Si and K.~Wang, \emph{{Pair production of
  doubly-charged scalars: Neutrino mass constraints and signals at the LHC}},
  \href{https://doi.org/10.1103/PhysRevD.76.075013}{\emph{Phys. Rev. D}
  {\bfseries 76} (2007) 075013}
  [\href{https://arxiv.org/abs/0706.0441}{{\ttfamily 0706.0441}}].

\bibitem{Akeroyd:2007zv}
A.G.~Akeroyd, M.~Aoki and H.~Sugiyama, \emph{{Probing Majorana Phases and
  Neutrino Mass Spectrum in the Higgs Triplet Model at the CERN LHC}},
  \href{https://doi.org/10.1103/PhysRevD.77.075010}{\emph{Phys. Rev. D}
  {\bfseries 77} (2008) 075010}
  [\href{https://arxiv.org/abs/0712.4019}{{\ttfamily 0712.4019}}].

\bibitem{Garayoa:2007fw}
J.~Garayoa and T.~Schwetz, \emph{{Neutrino mass hierarchy and Majorana CP
  phases within the Higgs triplet model at the LHC}},
  \href{https://doi.org/10.1088/1126-6708/2008/03/009}{\emph{JHEP} {\bfseries
  03} (2008) 009} [\href{https://arxiv.org/abs/0712.1453}{{\ttfamily
  0712.1453}}].

\bibitem{Perez:2008zc}
P.~Fileviez~Perez, T.~Han, G.-Y.~Huang, T.~Li and K.~Wang, \emph{{Testing a
  Neutrino Mass Generation Mechanism at the LHC}},
  \href{https://doi.org/10.1103/PhysRevD.78.071301}{\emph{Phys. Rev. D}
  {\bfseries 78} (2008) 071301}
  [\href{https://arxiv.org/abs/0803.3450}{{\ttfamily 0803.3450}}].

\bibitem{FileviezPerez:2008jbu}
P.~Fileviez~Perez, T.~Han, G.-y.~Huang, T.~Li and K.~Wang, \emph{{Neutrino
  Masses and the CERN LHC: Testing Type II Seesaw}},
  \href{https://doi.org/10.1103/PhysRevD.78.015018}{\emph{Phys. Rev. D}
  {\bfseries 78} (2008) 015018}
  [\href{https://arxiv.org/abs/0805.3536}{{\ttfamily 0805.3536}}].

\bibitem{Melfo:2011nx}
A.~Melfo, M.~Nemevsek, F.~Nesti, G.~Senjanovic and Y.~Zhang, \emph{{Type II
  Seesaw at LHC: The Roadmap}},
  \href{https://doi.org/10.1103/PhysRevD.85.055018}{\emph{Phys. Rev. D}
  {\bfseries 85} (2012) 055018}
  [\href{https://arxiv.org/abs/1108.4416}{{\ttfamily 1108.4416}}].

\bibitem{PhysRev.56.1184}
W.H.~Furry, \emph{On transition probabilities in double beta-disintegration},
  \href{https://doi.org/10.1103/PhysRev.56.1184}{\emph{Phys. Rev.} {\bfseries
  56} (1939) 1184}.

\bibitem{Rodejohann:2011mu}
W.~Rodejohann, \emph{{Neutrino-less Double Beta Decay and Particle Physics}},
  \href{https://doi.org/10.1142/S0218301311020186}{\emph{Int. J. Mod. Phys. E}
  {\bfseries 20} (2011) 1833}
  [\href{https://arxiv.org/abs/1106.1334}{{\ttfamily 1106.1334}}].

\bibitem{Agostini:2022zub}
M.~Agostini, G.~Benato, J.A.~Detwiler, J.~Men\'endez and F.~Vissani,
  \emph{{Toward the discovery of matter creation with neutrinoless double-beta
  decay}},  \href{https://arxiv.org/abs/2202.01787}{{\ttfamily 2202.01787}}.

\bibitem{KamLAND-Zen:2024eml}
{\scshape KamLAND-Zen} collaboration, \emph{{Search for Majorana Neutrinos with
  the Complete KamLAND-Zen Dataset}},
  \href{https://arxiv.org/abs/2406.11438}{{\ttfamily 2406.11438}}.

\bibitem{Schechter:1981bd}
J.~Schechter and J.~Valle, \emph{{Neutrinoless Double beta Decay in SU(2) x
  U(1) Theories}}, \href{https://doi.org/10.1103/PhysRevD.25.2951}{\emph{Phys.
  Rev. D} {\bfseries 25} (1982) 2951}.

\bibitem{Hirsch:2006yk}
M.~Hirsch, S.~Kovalenko and I.~Schmidt, \emph{{Extended black box theorem for
  lepton number and flavor violating processes}},
  \href{https://doi.org/10.1016/j.physletb.2006.09.012}{\emph{Phys. Lett. B}
  {\bfseries 642} (2006) 106}
  [\href{https://arxiv.org/abs/hep-ph/0608207}{{\ttfamily hep-ph/0608207}}].

\bibitem{Babu:2022ycv}
K.S.~Babu, R.K.~Barman, D.~Gon{\c{c}}alves and A.~Ismail, \emph{{Probing lepton
  number violation and Majorana nature of neutrinos at the LHC}},
  \href{https://doi.org/10.1007/JHEP06(2024)132}{\emph{JHEP} {\bfseries 06}
  (2024) 132} [\href{https://arxiv.org/abs/2212.08025}{{\ttfamily
  2212.08025}}].

\bibitem{Peng:2015aga}
T.~Peng, M.J.~Ramsey-Musolf and P.~Winslow, \emph{{TeV lepton number violation:
  From neutrinoless double-beta decay to the LHC}},
  \href{https://doi.org/10.1103/PhysRevD.93.093002}{\emph{Phys. Rev. D}
  {\bfseries 93} (2016) 093002}
  [\href{https://arxiv.org/abs/1508.04444}{{\ttfamily 1508.04444}}].

\bibitem{Babu:2025lsk}
K.S.~Babu, R.K.~Barman and D.~Gon{\c{c}}alves, \emph{{Lepton number violation
  at the LHC in radiative neutrino mass models with leptoquarks}},
  \href{https://doi.org/10.1103/vbbz-98kg}{\emph{Phys. Rev. D} {\bfseries 114}
  (2026) 055039} [\href{https://arxiv.org/abs/2512.22756}{{\ttfamily
  2512.22756}}].

\bibitem{Keung:1983uu}
W.-Y.~Keung and G.~Senjanovic, \emph{{Majorana Neutrinos and the Production of
  the Right-handed Charged Gauge Boson}},
  \href{https://doi.org/10.1103/PhysRevLett.50.1427}{\emph{Phys. Rev. Lett.}
  {\bfseries 50} (1983) 1427}.

\bibitem{Gninenko:2006br}
S.N.~Gninenko, M.M.~Kirsanov, N.V.~Krasnikov and V.A.~Matveev, \emph{{Detection
  of heavy Majorana neutrinos and right-handed bosons}},
  \href{https://doi.org/10.1134/S1063778807030039}{\emph{Phys. Atom. Nucl.}
  {\bfseries 70} (2007) 441}.

\bibitem{Maiezza:2010ic}
A.~Maiezza, M.~Nemevsek, F.~Nesti and G.~Senjanovic, \emph{{Left-Right Symmetry
  at LHC}}, \href{https://doi.org/10.1103/PhysRevD.82.055022}{\emph{Phys. Rev.
  D} {\bfseries 82} (2010) 055022}
  [\href{https://arxiv.org/abs/1005.5160}{{\ttfamily 1005.5160}}].

\bibitem{Nemevsek:2011hz}
M.~Nemevsek, F.~Nesti, G.~Senjanovic and Y.~Zhang, \emph{{First Limits on
  Left-Right Symmetry Scale from LHC Data}},
  \href{https://doi.org/10.1103/PhysRevD.83.115014}{\emph{Phys. Rev. D}
  {\bfseries 83} (2011) 115014}
  [\href{https://arxiv.org/abs/1103.1627}{{\ttfamily 1103.1627}}].

\bibitem{Chen:2011hc}
C.-Y.~Chen and P.S.B.~Dev, \emph{{Multi-Lepton Collider Signatures of Heavy
  Dirac and Majorana Neutrinos}},
  \href{https://doi.org/10.1103/PhysRevD.85.093018}{\emph{Phys. Rev. D}
  {\bfseries 85} (2012) 093018}
  [\href{https://arxiv.org/abs/1112.6419}{{\ttfamily 1112.6419}}].

\bibitem{Chakrabortty:2012pp}
J.~Chakrabortty, J.~Gluza, R.~Sevillano and R.~Szafron, \emph{{Left-Right
  Symmetry at LHC and Precise 1-Loop Low Energy Data}},
  \href{https://doi.org/10.1007/JHEP07(2012)038}{\emph{JHEP} {\bfseries 07}
  (2012) 038} [\href{https://arxiv.org/abs/1204.0736}{{\ttfamily 1204.0736}}].

\bibitem{Aguilar-Saavedra:2012grq}
J.A.~Aguilar-Saavedra and F.R.~Joaquim, \emph{{Measuring heavy neutrino
  couplings at the LHC}},
  \href{https://doi.org/10.1103/PhysRevD.86.073005}{\emph{Phys. Rev. D}
  {\bfseries 86} (2012) 073005}
  [\href{https://arxiv.org/abs/1207.4193}{{\ttfamily 1207.4193}}].

\bibitem{Han:2012vk}
T.~Han, I.~Lewis, R.~Ruiz and Z.-g.~Si, \emph{{Lepton Number Violation and
  $W^\prime$ Chiral Couplings at the LHC}},
  \href{https://doi.org/10.1103/PhysRevD.87.035011}{\emph{Phys. Rev. D}
  {\bfseries 87} (2013) 035011}
  [\href{https://arxiv.org/abs/1211.6447}{{\ttfamily 1211.6447}}].

\bibitem{Chen:2013foz}
C.-Y.~Chen, P.S.B.~Dev and R.N.~Mohapatra, \emph{{Probing Heavy-Light Neutrino
  Mixing in Left-Right Seesaw Models at the LHC}},
  \href{https://doi.org/10.1103/PhysRevD.88.033014}{\emph{Phys. Rev. D}
  {\bfseries 88} (2013) 033014}
  [\href{https://arxiv.org/abs/1306.2342}{{\ttfamily 1306.2342}}].

\bibitem{Dev:2013wba}
P.S.B.~Dev, A.~Pilaftsis and U.-k.~Yang, \emph{{New Production Mechanism for
  Heavy Neutrinos at the LHC}},
  \href{https://doi.org/10.1103/PhysRevLett.112.081801}{\emph{Phys. Rev. Lett.}
  {\bfseries 112} (2014) 081801}
  [\href{https://arxiv.org/abs/1308.2209}{{\ttfamily 1308.2209}}].

\bibitem{Dutta:2014dba}
B.~Dutta, R.~Eusebi, Y.~Gao, T.~Ghosh and T.~Kamon, \emph{{Exploring the doubly
  charged Higgs boson of the left-right symmetric model using vector boson
  fusionlike events at the LHC}},
  \href{https://doi.org/10.1103/PhysRevD.90.055015}{\emph{Phys. Rev. D}
  {\bfseries 90} (2014) 055015}
  [\href{https://arxiv.org/abs/1404.0685}{{\ttfamily 1404.0685}}].

\bibitem{Gluza:2015goa}
J.~Gluza and T.~Jeli\'nski, \emph{{Heavy neutrinos and the pp $\rightarrow$
  lljj CMS data}},
  \href{https://doi.org/10.1016/j.physletb.2015.06.077}{\emph{Phys. Lett. B}
  {\bfseries 748} (2015) 125}
  [\href{https://arxiv.org/abs/1504.05568}{{\ttfamily 1504.05568}}].

\bibitem{Ng:2015hba}
J.N.~Ng, A.~de~la Puente and B.W.-P.~Pan, \emph{{Search for Heavy Right-Handed
  Neutrinos at the LHC and Beyond in the Same-Sign Same-Flavor Leptons Final
  State}}, \href{https://doi.org/10.1007/JHEP12(2015)172}{\emph{JHEP}
  {\bfseries 12} (2015) 172}
  [\href{https://arxiv.org/abs/1505.01934}{{\ttfamily 1505.01934}}].

\bibitem{Maiezza:2015lza}
A.~Maiezza, M.~Nemev\v{s}ek and F.~Nesti, \emph{{Lepton Number Violation in
  Higgs Decay at LHC}},
  \href{https://doi.org/10.1103/PhysRevLett.115.081802}{\emph{Phys. Rev. Lett.}
  {\bfseries 115} (2015) 081802}
  [\href{https://arxiv.org/abs/1503.06834}{{\ttfamily 1503.06834}}].

\bibitem{Deppisch:2015qwa}
F.F.~Deppisch, P.S.~Bhupal~Dev and A.~Pilaftsis, \emph{{Neutrinos and Collider
  Physics}}, \href{https://doi.org/10.1088/1367-2630/17/7/075019}{\emph{New J.
  Phys.} {\bfseries 17} (2015) 075019}
  [\href{https://arxiv.org/abs/1502.06541}{{\ttfamily 1502.06541}}].

\bibitem{Degrande:2016aje}
C.~Degrande, O.~Mattelaer, R.~Ruiz and J.~Turner, \emph{{Fully-Automated
  Precision Predictions for Heavy Neutrino Production Mechanisms at Hadron
  Colliders}}, \href{https://doi.org/10.1103/PhysRevD.94.053002}{\emph{Phys.
  Rev. D} {\bfseries 94} (2016) 053002}
  [\href{https://arxiv.org/abs/1602.06957}{{\ttfamily 1602.06957}}].

\bibitem{Dev:2016dja}
P.S.B.~Dev, R.N.~Mohapatra and Y.~Zhang, \emph{{Probing the Higgs Sector of the
  Minimal Left-Right Symmetric Model at Future Hadron Colliders}},
  \href{https://doi.org/10.1007/JHEP05(2016)174}{\emph{JHEP} {\bfseries 05}
  (2016) 174} [\href{https://arxiv.org/abs/1602.05947}{{\ttfamily
  1602.05947}}].

\bibitem{Roitgrund:2017byx}
A.~Roitgrund, \emph{{Search for like-sign dileptons plus two jets signal in the
  framework of the manifest left-right symmetric model}},
  \href{https://arxiv.org/abs/1704.07772}{{\ttfamily 1704.07772}}.

\bibitem{Nemevsek:2018bbt}
M.~Nemev\v{s}ek, F.~Nesti and G.~Popara, \emph{{Keung-Senjanovi\'c process at
  the LHC: From lepton number violation to displaced vertices to invisible
  decays}}, \href{https://doi.org/10.1103/PhysRevD.97.115018}{\emph{Phys. Rev.
  D} {\bfseries 97} (2018) 115018}
  [\href{https://arxiv.org/abs/1801.05813}{{\ttfamily 1801.05813}}].

\bibitem{Dicus:1991fk}
D.A.~Dicus, D.D.~Karatas and P.~Roy, \emph{{Lepton nonconservation at
  supercollider energies}},
  \href{https://doi.org/10.1103/PhysRevD.44.2033}{\emph{Phys. Rev. D}
  {\bfseries 44} (1991) 2033}.

\bibitem{Datta:1993nm}
A.~Datta, M.~Guchait and A.~Pilaftsis, \emph{{Probing lepton number violation
  via majorana neutrinos at hadron supercolliders}},
  \href{https://doi.org/10.1103/PhysRevD.50.3195}{\emph{Phys. Rev. D}
  {\bfseries 50} (1994) 3195}
  [\href{https://arxiv.org/abs/hep-ph/9311257}{{\ttfamily hep-ph/9311257}}].

\bibitem{Ali:2001gsa}
A.~Ali, A.V.~Borisov and N.B.~Zamorin, \emph{{Majorana neutrinos and same sign
  dilepton production at LHC and in rare meson decays}},
  \href{https://doi.org/10.1007/s100520100702}{\emph{Eur. Phys. J. C}
  {\bfseries 21} (2001) 123}
  [\href{https://arxiv.org/abs/hep-ph/0104123}{{\ttfamily hep-ph/0104123}}].

\bibitem{Han:2006ip}
T.~Han and B.~Zhang, \emph{{Signatures for Majorana neutrinos at hadron
  colliders}}, \href{https://doi.org/10.1103/PhysRevLett.97.171804}{\emph{Phys.
  Rev. Lett.} {\bfseries 97} (2006) 171804}
  [\href{https://arxiv.org/abs/hep-ph/0604064}{{\ttfamily hep-ph/0604064}}].

\bibitem{Kersten:2007vk}
J.~Kersten and A.Y.~Smirnov, \emph{{Right-Handed Neutrinos at CERN LHC and the
  Mechanism of Neutrino Mass Generation}},
  \href{https://doi.org/10.1103/PhysRevD.76.073005}{\emph{Phys. Rev. D}
  {\bfseries 76} (2007) 073005}
  [\href{https://arxiv.org/abs/0705.3221}{{\ttfamily 0705.3221}}].

\bibitem{delAguila:2007qnc}
F.~del Aguila, J.A.~Aguilar-Saavedra and R.~Pittau, \emph{{Heavy neutrino
  signals at large hadron colliders}},
  \href{https://doi.org/10.1088/1126-6708/2007/10/047}{\emph{JHEP} {\bfseries
  10} (2007) 047} [\href{https://arxiv.org/abs/hep-ph/0703261}{{\ttfamily
  hep-ph/0703261}}].

\bibitem{Atre:2009rg}
A.~Atre, T.~Han, S.~Pascoli and B.~Zhang, \emph{{The Search for Heavy Majorana
  Neutrinos}}, \href{https://doi.org/10.1088/1126-6708/2009/05/030}{\emph{JHEP}
  {\bfseries 05} (2009) 030} [\href{https://arxiv.org/abs/0901.3589}{{\ttfamily
  0901.3589}}].

\bibitem{Alva:2014gxa}
D.~Alva, T.~Han and R.~Ruiz, \emph{{Heavy Majorana neutrinos from $W\gamma$
  fusion at hadron colliders}},
  \href{https://doi.org/10.1007/JHEP02(2015)072}{\emph{JHEP} {\bfseries 02}
  (2015) 072} [\href{https://arxiv.org/abs/1411.7305}{{\ttfamily 1411.7305}}].

\bibitem{Das:2015toa}
A.~Das and N.~Okada, \emph{{Improved bounds on the heavy neutrino productions
  at the LHC}}, \href{https://doi.org/10.1103/PhysRevD.93.033003}{\emph{Phys.
  Rev. D} {\bfseries 93} (2016) 033003}
  [\href{https://arxiv.org/abs/1510.04790}{{\ttfamily 1510.04790}}].

\bibitem{Das:2016hof}
A.~Das, P.~Konar and S.~Majhi, \emph{{Production of Heavy neutrino in
  next-to-leading order QCD at the LHC and beyond}},
  \href{https://doi.org/10.1007/JHEP06(2016)019}{\emph{JHEP} {\bfseries 06}
  (2016) 019} [\href{https://arxiv.org/abs/1604.00608}{{\ttfamily
  1604.00608}}].

\bibitem{Das:2017gke}
A.~Das, P.~Konar and A.~Thalapillil, \emph{{Jet substructure shedding light on
  heavy Majorana neutrinos at the LHC}},
  \href{https://doi.org/10.1007/JHEP02(2018)083}{\emph{JHEP} {\bfseries 02}
  (2018) 083} [\href{https://arxiv.org/abs/1709.09712}{{\ttfamily
  1709.09712}}].

\bibitem{Drewes:2019byd}
M.~Drewes, J.~Klari\'c and P.~Klose, \emph{{On lepton number violation in heavy
  neutrino decays at colliders}},
  \href{https://doi.org/10.1007/JHEP11(2019)032}{\emph{JHEP} {\bfseries 11}
  (2019) 032} [\href{https://arxiv.org/abs/1907.13034}{{\ttfamily
  1907.13034}}].

\bibitem{Fuks:2020att}
B.~Fuks, J.~Neundorf, K.~Peters, R.~Ruiz and M.~Saimpert, \emph{{Majorana
  neutrinos in same-sign $W^\pm W^\pm$ scattering at the LHC: Breaking the TeV
  barrier}}, \href{https://doi.org/10.1103/PhysRevD.103.055005}{\emph{Phys.
  Rev. D} {\bfseries 103} (2021) 055005}
  [\href{https://arxiv.org/abs/2011.02547}{{\ttfamily 2011.02547}}].

\bibitem{Bolton:2024thn}
P.D.~Bolton, J.~Kriewald, M.~Nemev{\v{s}}ek, F.~Nesti and J.C.~Vasquez,
  \emph{{Hadron colliders signatures of lepton number violation in the type II
  seesaw model}},
  \href{https://doi.org/10.1103/PhysRevD.111.035016}{\emph{Phys. Rev. D}
  {\bfseries 111} (2025) 035016}
  [\href{https://arxiv.org/abs/2408.00833}{{\ttfamily 2408.00833}}].

\bibitem{CMS:2021dzb}
{\scshape CMS} collaboration, \emph{{Search for a right-handed W boson and a
  heavy neutrino in proton-proton collisions at $ \sqrt{s} $ = 13 TeV}},
  \href{https://doi.org/10.1007/JHEP04(2022)047}{\emph{JHEP} {\bfseries 04}
  (2022) 047} [\href{https://arxiv.org/abs/2112.03949}{{\ttfamily
  2112.03949}}].

\bibitem{AlAli:2021let}
H.~Al~Ali et~al., \emph{{The muon Smasher{\textquoteright}s guide}},
  \href{https://doi.org/10.1088/1361-6633/ac6678}{\emph{Rept. Prog. Phys.}
  {\bfseries 85} (2022) 084201}
  [\href{https://arxiv.org/abs/2103.14043}{{\ttfamily 2103.14043}}].

\bibitem{Accettura:2023ked}
C.~Accettura et~al., \emph{{Towards a muon collider}},
  \href{https://doi.org/10.1140/epjc/s10052-023-11889-x}{\emph{Eur. Phys. J. C}
  {\bfseries 83} (2023) 864}
  [\href{https://arxiv.org/abs/2303.08533}{{\ttfamily 2303.08533}}].

\bibitem{InternationalMuonCollider:2025sys}
{\scshape International Muon Collider} collaboration, \emph{{The Muon
  Collider}},  \href{https://arxiv.org/abs/2504.21417}{{\ttfamily 2504.21417}}.

\bibitem{Mekala:2023diu}
K.~M{\k{e}}ka{\l}a, J.~Reuter and A.F.~{\.Z}arnecki, \emph{{Optimal search
  reach for heavy neutral leptons at a muon collider}},
  \href{https://doi.org/10.1016/j.physletb.2023.137945}{\emph{Phys. Lett. B}
  {\bfseries 841} (2023) 137945}
  [\href{https://arxiv.org/abs/2301.02602}{{\ttfamily 2301.02602}}].

\bibitem{Kwok:2023dck}
T.H.~Kwok, L.~Li, T.~Liu and A.~Rock, \emph{{Searching for heavy neutral
  leptons at a future muon collider}},
  \href{https://doi.org/10.1103/PhysRevD.110.075009}{\emph{Phys. Rev. D}
  {\bfseries 110} (2024) 075009}
  [\href{https://arxiv.org/abs/2301.05177}{{\ttfamily 2301.05177}}].

\bibitem{Li:2023tbx}
P.~Li, Z.~Liu and K.-F.~Lyu, \emph{{Heavy neutral leptons at muon colliders}},
  \href{https://doi.org/10.1007/JHEP03(2023)231}{\emph{JHEP} {\bfseries 03}
  (2023) 231} [\href{https://arxiv.org/abs/2301.07117}{{\ttfamily
  2301.07117}}].

\bibitem{Mikulenko:2023ezx}
O.~Mikulenko and M.~Marinichenko, \emph{{Measuring lepton number violation in
  heavy neutral lepton decays at the future muon collider}},
  \href{https://doi.org/10.1007/JHEP01(2024)032}{\emph{JHEP} {\bfseries 01}
  (2024) 032} [\href{https://arxiv.org/abs/2309.16837}{{\ttfamily
  2309.16837}}].

\bibitem{Cao:2024rzb}
Q.-H.~Cao, K.~Cheng and Y.~Liu, \emph{{Distinguishing Dirac from Majorana Heavy
  Neutrino at Future Lepton Colliders}},
  \href{https://doi.org/10.1103/PhysRevLett.134.021801}{\emph{Phys. Rev. Lett.}
  {\bfseries 134} (2025) 021801}
  [\href{https://arxiv.org/abs/2403.06561}{{\ttfamily 2403.06561}}].

\bibitem{Li:2023lkl}
T.~Li, C.-Y.~Yao and M.~Yuan, \emph{{Searching for heavy neutral lepton and
  lepton number violation through VBS at high-energy muon colliders}},
  \href{https://doi.org/10.1007/JHEP09(2023)131}{\emph{JHEP} {\bfseries 09}
  (2023) 131} [\href{https://arxiv.org/abs/2306.17368}{{\ttfamily
  2306.17368}}].

\bibitem{Yang:2025jxc}
F.-X.~Yang, F.-L.~Shao, Z.-L.~Han, F.~Huang, Y.~Jin and H.~Li, \emph{{Lepton
  number violation Higgs decay at muon collider}},
  \href{https://doi.org/10.1007/JHEP09(2025)200}{\emph{JHEP} {\bfseries 09}
  (2025) 200} [\href{https://arxiv.org/abs/2505.07331}{{\ttfamily
  2505.07331}}].

\bibitem{Rizzo:1981dla}
T.G.~Rizzo, \emph{{Doubly Charged Higgs Bosons and Lepton Number Violating
  Processes}}, \href{https://doi.org/10.1103/PhysRevD.27.657}{\emph{Phys. Rev.
  D} {\bfseries 25} (1982) 1355}.

\bibitem{Crivellin:2018ahj}
A.~Crivellin, M.~Ghezzi, L.~Panizzi, G.M.~Pruna and A.~Signer, \emph{{Low- and
  high-energy phenomenology of a doubly charged scalar}},
  \href{https://doi.org/10.1103/PhysRevD.99.035004}{\emph{Phys. Rev. D}
  {\bfseries 99} (2019) 035004}
  [\href{https://arxiv.org/abs/1807.10224}{{\ttfamily 1807.10224}}].

\bibitem{Belfkir:2023lot}
M.~Belfkir, T.A.~Chowdhury and S.~Nasri, \emph{{Doubly-charged scalars of the
  minimal left-right symmetric model at muon colliders}},
  \href{https://doi.org/10.1016/j.physletb.2024.138605}{\emph{Phys. Lett. B}
  {\bfseries 852} (2024) 138605}
  [\href{https://arxiv.org/abs/2307.16111}{{\ttfamily 2307.16111}}].

\bibitem{Jueid:2023qcf}
A.~Jueid, T.A.~Chowdhury, S.~Nasri and S.~Saad, \emph{{Probing Zee-Babu states
  at muon colliders}},
  \href{https://doi.org/10.1103/PhysRevD.109.075011}{\emph{Phys. Rev. D}
  {\bfseries 109} (2024) 075011}
  [\href{https://arxiv.org/abs/2306.01255}{{\ttfamily 2306.01255}}].

\bibitem{Jia:2024wqi}
J.-C.~Jia, Z.-L.~Han, F.~Huang, Y.~Jin and H.~Li, \emph{{Production of single
  doubly charged Higgs bosons at muon colliders}},
  \href{https://doi.org/10.1103/PhysRevD.111.015009}{\emph{Phys. Rev. D}
  {\bfseries 111} (2025) 015009}
  [\href{https://arxiv.org/abs/2409.16582}{{\ttfamily 2409.16582}}].

\bibitem{Li:2023ksw}
T.~Li, C.-Y.~Yao and M.~Yuan, \emph{{Revealing the origin of neutrino masses
  through the Type II Seesaw mechanism at high-energy muon colliders}},
  \href{https://doi.org/10.1007/JHEP03(2023)137}{\emph{JHEP} {\bfseries 03}
  (2023) 137} [\href{https://arxiv.org/abs/2301.07274}{{\ttfamily
  2301.07274}}].

\bibitem{Maharathy:2023dtp}
S.P.~Maharathy and M.~Mitra, \emph{{Type-II see-saw at
  {\ensuremath{\mu}}+{\ensuremath{\mu}}{\ensuremath{-}} collider}},
  \href{https://doi.org/10.1016/j.physletb.2023.138105}{\emph{Phys. Lett. B}
  {\bfseries 844} (2023) 138105}
  [\href{https://arxiv.org/abs/2304.08732}{{\ttfamily 2304.08732}}].

\bibitem{Frank:2026vpe}
M.~Frank, B.~Fuks, C.~Majumdar and S.~Senapati, \emph{{Multiboson Signatures of
  Doubly Charged Scalars at a Same-Sign Muon Collider}},
  \href{https://arxiv.org/abs/2607.15356}{{\ttfamily 2607.15356}}.

\bibitem{Kanemura:2012rs}
S.~Kanemura and K.~Yagyu, \emph{{Radiative corrections to electroweak
  parameters in the Higgs triplet model and implication with the recent Higgs
  boson searches}},
  \href{https://doi.org/10.1103/PhysRevD.85.115009}{\emph{Phys. Rev. D}
  {\bfseries 85} (2012) 115009}
  [\href{https://arxiv.org/abs/1201.6287}{{\ttfamily 1201.6287}}].

\bibitem{Hamada:2022mua}
Y.~Hamada, R.~Kitano, R.~Matsudo, H.~Takaura and M.~Yoshida,
  \emph{{$\mu$TRISTAN}},
  \href{https://doi.org/10.1093/ptep/ptac059}{\emph{PTEP} {\bfseries 2022}
  (2022) 053B02} [\href{https://arxiv.org/abs/2201.06664}{{\ttfamily
  2201.06664}}].

\bibitem{Rodejohann:2010jh}
W.~Rodejohann, \emph{{Inverse Neutrino-less Double Beta Decay Revisited:
  Neutrinos, Higgs Triplets and a Muon Collider}},
  \href{https://doi.org/10.1103/PhysRevD.81.114001}{\emph{Phys. Rev. D}
  {\bfseries 81} (2010) 114001}
  [\href{https://arxiv.org/abs/1005.2854}{{\ttfamily 1005.2854}}].

\bibitem{MuonCollider:2022glg}
{\scshape Muon Collider} collaboration, \emph{{Promising Technologies and
  R{\&}D Directions for the Future Muon Collider Detectors}},
  \href{https://arxiv.org/abs/2203.07224}{{\ttfamily 2203.07224}}.

\bibitem{deLima:2024ohf}
C.H.~de~Lima, D.~McKeen, J.N.~Ng, M.~Shamma and D.~Tuckler, \emph{{Probing
  lepton number violation at same-sign lepton colliders}},
  \href{https://doi.org/10.1103/PhysRevD.111.075002}{\emph{Phys. Rev. D}
  {\bfseries 111} (2025) 075002}
  [\href{https://arxiv.org/abs/2411.15303}{{\ttfamily 2411.15303}}].

\bibitem{Alwall:2014hca}
J.~Alwall, R.~Frederix, S.~Frixione, V.~Hirschi, F.~Maltoni, O.~Mattelaer
  et~al., \emph{{The automated computation of tree-level and next-to-leading
  order differential cross sections, and their matching to parton shower
  simulations}}, \href{https://doi.org/10.1007/JHEP07(2014)079}{\emph{JHEP}
  {\bfseries 07} (2014) 079} [\href{https://arxiv.org/abs/1405.0301}{{\ttfamily
  1405.0301}}].

\bibitem{Fuks:2019clu}
B.~Fuks, M.~Nemev\v~sek and R.~Ruiz, \emph{{Doubly Charged Higgs Boson
  Production at Hadron Colliders}},
  \href{https://doi.org/10.1103/PhysRevD.101.075022}{\emph{Phys. Rev. D}
  {\bfseries 101} (2020) 075022}
  [\href{https://arxiv.org/abs/1912.08975}{{\ttfamily 1912.08975}}].

\bibitem{Sjostrand:2007gs}
T.~Sjostrand, S.~Mrenna and P.Z.~Skands, \emph{{A Brief Introduction to PYTHIA
  8.1}}, \href{https://doi.org/10.1016/j.cpc.2008.01.036}{\emph{Comput. Phys.
  Commun.} {\bfseries 178} (2008) 852}
  [\href{https://arxiv.org/abs/0710.3820}{{\ttfamily 0710.3820}}].

\bibitem{deFavereau:2013fsa}
{\scshape DELPHES 3} collaboration, \emph{{DELPHES 3, A modular framework for
  fast simulation of a generic collider experiment}},
  \href{https://doi.org/10.1007/JHEP02(2014)057}{\emph{JHEP} {\bfseries 02}
  (2014) 057} [\href{https://arxiv.org/abs/1307.6346}{{\ttfamily 1307.6346}}].

\bibitem{Esteban:2024eli}
I.~Esteban, M.C.~Gonzalez-Garcia, M.~Maltoni, I.~Martinez-Soler,
  J.a.P.~Pinheiro and T.~Schwetz, \emph{{NuFit-6.0: updated global analysis of
  three-flavor neutrino oscillations}},
  \href{https://doi.org/10.1007/JHEP12(2024)216}{\emph{JHEP} {\bfseries 12}
  (2024) 216} [\href{https://arxiv.org/abs/2410.05380}{{\ttfamily
  2410.05380}}].

\bibitem{Boronat:2014hva}
M.~Boronat, J.~Fuster, I.~Garcia, E.~Ros and M.~Vos, \emph{{A robust jet
  reconstruction algorithm for high-energy lepton colliders}},
  \href{https://doi.org/10.1016/j.physletb.2015.08.055}{\emph{Phys. Lett. B}
  {\bfseries 750} (2015) 95} [\href{https://arxiv.org/abs/1404.4294}{{\ttfamily
  1404.4294}}].

\bibitem{Cacciari:2011ma}
M.~Cacciari, G.P.~Salam and G.~Soyez, \emph{{FastJet User Manual}},
  \href{https://doi.org/10.1140/epjc/s10052-012-1896-2}{\emph{Eur. Phys. J. C}
  {\bfseries 72} (2012) 1896}
  [\href{https://arxiv.org/abs/1111.6097}{{\ttfamily 1111.6097}}].

\bibitem{Butterworth:2008iy}
J.M.~Butterworth, A.R.~Davison, M.~Rubin and G.P.~Salam, \emph{{Jet
  substructure as a new Higgs search channel at the LHC}},
  \href{https://doi.org/10.1103/PhysRevLett.100.242001}{\emph{Phys. Rev. Lett.}
  {\bfseries 100} (2008) 242001}
  [\href{https://arxiv.org/abs/0802.2470}{{\ttfamily 0802.2470}}].

\bibitem{ALRead2002}
A.L.~Read, \emph{Presentation of search results: the cls technique},
  \href{https://doi.org/10.1088/0954-3899/28/10/313}{\emph{Journal of Physics
  G: Nuclear and Particle Physics} {\bfseries 28} (2002) 2693}.

\end{thebibliography}

\providecommand{\href}[2]{#2}\begingroup\raggedright\endgroup

\end{document}